\documentclass[11pt]{article}
\usepackage[T1]{fontenc}
\usepackage[utf8]{inputenc}
\usepackage{lmodern}
\usepackage{amsmath,amssymb,bm}
\usepackage{graphicx,booktabs,tabularx,array,multirow}
\usepackage[letterpaper,margin=0.81in]{geometry}
\usepackage{microtype}
\usepackage{enumitem}
\usepackage{caption}
\usepackage{xcolor}
\usepackage{hyperref}
\usepackage{siunitx}
\usepackage{float}
\usepackage[title]{appendix}
\hypersetup{colorlinks=true,linkcolor=black,citecolor=black,urlcolor=blue!45!black}
\newcommand{\Co}{\mathrm{Co}}
\newcommand{\DF}{\mathrm{DF}}
\newcommand{\cf}{\mathrm{CF}}
\newcommand{\ex}{\mathrm{ex}}

\newcommand{\Tr}{\operatorname{Tr}}
\title{\bfseries An atomic-wavefunction route to rapid screening of rare-earth magnetic anisotropy:\\[4pt]
Crystal-field levels and anisotropy in $R\Co_{5}$}
\author{Zhen Zhang$^{1}$ and Vladimir P. Antropov$^{2,3}$\\[3pt]
\small $^{1}$Department of Physics, College of Physical Science and Technology, Xiamen University, Xiamen 361005, China\\
\small $^{2}$Department of Physics and Astronomy, Iowa State University, Ames, Iowa 50011, USA\\
\small $^{3}$Ames National Laboratory, Ames, Iowa 50011, USA\\[2pt]
\small Correspondence: \texttt{zhenzhang@xmu.edu.cn}; \texttt{antropov@ameslab.gov}}
\date{}
\begin{document}
\maketitle
\vspace{-1.2em}
\begin{abstract}
Rare-earth (RE) crystal-field theory assumes integer $4f^n$ occupation, approximate $LS$ coupling, and Hund-rule atomic states. We propose, develop, and test a low-cost anisotropy add-on for high-throughput density-functional searches and artificial intelligence/machine learning (AI/ML) screening of structurally selected RE magnets. A collinear calculation with magnetic $4f$ electrons in the core supplies the nonspherical crystal potential. Direct integration with tabulated Dirac--Fock wavefunctions gives single-ion anisotropy, magnetic-dipole spectra, and temperature-dependent easy directions without repeated spin--orbit-coupled self-consistency. Tests on the $R\Co_5$ series show that anisotropy depends strongly on the radial localization of the atomic wavefunction and the spatial variation of the crystal potential. With fixed exchange fields and a transferred Co anisotropy, the model gives thermal plane--cone--axis reorientation and reproduces its sequence in NdCo$_5$, but not the observed low-temperature cone states in PrCo$_5$ and HoCo$_5$. SmCo$_5$ excitation energies agree with neutron data when the experimentally inferred exchange field is used, whereas the calculated hexagonal field in NdCo$_5$ is too weak to reproduce its spectrum. Tests of self-consistent valence response and crystal-field projection establish the limits of the fixed-potential approximation. Comparison with measured anisotropy coefficients shows reasonable agreement for some compounds but substantial overestimates of the negative local curvature in others. The resulting crystal-field levels, anisotropy, and sensitivity indicators can provide physics-based AI/ML targets and screening descriptors, although no predictive AI/ML model is trained here. Quantitative predictions require validated local potentials and exchange fields.
\end{abstract}

\section{Introduction: the atomic wavefunction in crystal-field theory}

Rare-earth (RE) anisotropy depends on the atomic $4f$ wavefunction and the nonspherical potential of the solid. In most RE ions, localized $4f$ states retain a substantial orbital moment. Intra-atomic interactions establish the ionic state; the weaker crystal field splits its levels and selects the preferred orientation. The crystalline environment and valence charge determine the nonspherical potential, while the transition-metal sublattice supplies the exchange field acting on the $4f$ shell. A solid-state calculation may reproduce the spin moment but not the anisotropy if it loses the appropriate atomic state.

Crystal-field theory (CFT) describes the splitting of atomic terms by the crystalline potential. The role of crystal symmetry and the Stevens operator description were established in Refs.~\cite{bethe1929,stevens1952}. Hartree--Fock radial functions provided quantitative atomic matrix elements, while the standard angular-momentum conventions and applications were collected in Refs.~\cite{freeman1962,hutchings1964}. The localized ionic wavefunction and the crystalline potential enter CFT as separate inputs.

For RE ions, CFT assumes an integer $4f^n$ configuration, usually $R^{3+}$, approximate $LS$ coupling, and a Hund-rule atomic state. The intra-atomic Coulomb interaction establishes the atomic terms $|4f^n;LSJM\rangle$, while spin--orbit coupling separates the $J$ multiplets and Hund's rules select the ground $L$, $S$, and $J$. Atomic Hartree--Fock, Dirac--Fock, or more elaborate calculations provide the wavefunctions. Intermediate coupling and configuration mixing can be included by enlarging the atomic basis.

These assumptions remain central to localized-ion CFT; they are not limited to its early applications. RE anisotropy calculations in the 1970s and 1980s applied this atomic-state prescription to intermetallics. Stevens operators were used for $R\Co_5$ and $R_2\Co_{17}$ \cite{earlyrco5}. In SmCo$_5$, crystal-field coupling between different Sm$^{3+}$ $J$ multiplets was calculated \cite{dewijn1973,buschow1974}, and the excited $^6H_{7/2}$ and $^6H_{9/2}$ multiplets were explicitly retained \cite{sankar1975}. Other RE--Co calculations included both crystal and exchange fields and examined strong $J$ mixing in SmCo$_5$ \cite{szpunar1979,szpunar1981}. Calculations across the $R\Co_5$ series combined Hund-rule ionic states, atomic radial moments, and a separate Co molecular field \cite{radwanski1986,radwanskiField}; later work retained the same atomic-state prescription \cite{radwanski2002}. These calculations differed in their crystal-field parameters, exchange fields, and treatment of excited multiplets.

Spin-polarized electronic-structure methods, including density-functional theory (DFT), describe the valence density, but treating localized $4f$ states remains difficult. Local and semilocal exchange-correlation potentials retain one-electron self-interaction, which can change $4f$ occupations, radial localization, and crystal-field splittings. Unconstrained local-density (LDA) and generalized-gradient (GGA) approximations do not enforce an integer $4f^n$ ionic state, $LS$ coupling, or the Hund-rule multiplets required by localized-ion CFT. A Hubbard $U$ does not necessarily recover the correct Hund-rule state \cite{zhang2025,delange2017}. The early LDA+$U$ application to the RE monopnictide CeSb used a Hund-rule prescription for the occupied $4f$ orbital state \cite{liechtenstein1994}.

The standard model of RE magnetism treats the $4f$ shell as atomic-like, with a selected valence and approximately $LS$-coupled multiplets acted on by the crystal field. The standard model was examined using DFT combined with dynamical mean-field theory (DMFT) and the Hubbard-I approximation in Ref.~\cite{locht2016}. Hubbard-I retains atomic multiplets by neglecting explicit impurity--bath hybridization in its atomic solver; embedding its self-energy in the lattice Green function can nevertheless produce small hybridization effects. The frozen-$4f$-core and constrained Hund-rule methods impose the localized atomic state differently \cite{delange2017,pourovskii2020,zhang2025}. Neither Hubbard-I nor the frozen-core model alone establishes the accuracy of the nonspherical solid-state potential, and strong $4f$--Co hybridization requires a treatment beyond the atomic solver.

We develop and test an implementation of this established CFT approach using atomic Dirac--Fock wavefunctions for the $4f$ shell and a collinear spin-polarized calculation with a frozen magnetic $4f$ core for the crystal potential. The single-ion Hamiltonian then gives the anisotropy and excitation spectrum at specified field directions and temperatures. Compared with the established single-ion model and the earlier constrained-electronic-structure study of $R\Co_5$ \cite{radwanski1986,zhang2025}, we integrate the radial crystal-field profiles with the atomic spinors and use the resulting matrices for both anisotropy and spectral calculations. Within this frozen-potential approximation, evaluating a new field direction requires no further self-consistency cycle. This computational property does not establish that the crystal potential is unchanged by rotation of the $4f$ shell. We also examine how thermal population of the single-ion levels changes the equilibrium magnetization angle in PrCo$_5$, NdCo$_5$, and HoCo$_5$, after adding a fixed Co easy-axis contribution.

The intended use is an anisotropy add-on to high-throughput (HTP) and AI/ML searches that have already selected plausible crystal structures and magnetic reference states. The band-structure calculation supplies the site-resolved self-consistent potential, rather than crystal-field levels directly; its eigenvalues alone do not specify the $4f$ crystal field. The atomic $4f$ spinors and angular tensors are calculated once per ion and reused across structures. Structural stability, ordering, and transition-metal anisotropy remain separate calculations. A computational realization of the approach has been prepared as the CFATOM add-on package for Quantum ESPRESSO (QE) and ELK; the calculations reported here test the QE route.

\section{A fast atomic-wavefunction formulation}

\subsection{What is calculated in the solid}

We consider an $R^{3+}$ ion with a Hund-rule $4f^n$ atomic state. In the solid-state calculation the $4f$ charge is frozen and spherical, while a fixed radial $4f$ spin density enters the valence exchange-correlation (XC) functional. This magnetic-core contribution polarizes the $5d$, $6s$, $5s$, $5p$, and neighboring transition-metal states without introducing narrow $4f$ bands at the Fermi energy. We use the Perdew--Burke--Ernzerhof (PBE) functional in a collinear calculation with a magnetic $4f$ core in QE \cite{qe2017}. The orbital moment and $4f$ anisotropy are calculated later from the atomic Hamiltonian, not from the scalar-relativistic solid-state calculation.

At the RE site the nonspherical part of the effective one-electron potential is expanded as
\begin{equation}
V_{\cf}(r,\hat{\bm r})=\sum_{kq}V_{kq}(r)\,f_{kq}(\hat{\bm r}),
\label{eq:vfield}
\end{equation}
where $f_{kq}$ are fixed real harmonics and $V_{kq}(r)$ are radial coefficients. For the $6/mmm$ site symmetry of $R\Co_5$, the allowed terms acting on the $4f$ shell are $(k,q)=(2,0),(4,0),(6,0),(6,6)$. Other structures require the harmonics allowed by the RE site symmetry.

The band-structure calculation must provide the crystal structure, collinear magnetic reference, and self-consistent local Coulomb and exchange--correlation potentials near each RE site. In QE, we expand the self-consistent local potential in real harmonics. An ELK interface can use the all-electron muffin-tin potential and its spherical-harmonic components with the same radial and angular conventions; the two interfaces have not yet been compared quantitatively. In either case, the required output is the radial crystal-field potential $V_{kq}(r)$, not a fit to the band energies. Coulomb-only, spin-averaged Kohn--Sham (KS), and selected collinear spin-channel potentials are retained separately. A single spin-channel potential cannot represent the full nonspherical XC field, which also acts on the spin. We use it only as a check. The local XC potential can have short-range components poorly represented on the FFT grid, whereas the Coulomb part is band limited by the plane-wave representation. High-rank XC projections require independent checks, as tested in Appendix~\ref{app:xcgrid}.

In the conventional Stevens approximation, the radial potential is taken as $V_{kq}(r)=A_{kq}r^k$. The resulting crystal-field Hamiltonian is
\begin{equation}
H_{\cf}^{(J)}=\sum_{kq}A_{kq}\langle r^k\rangle\,\theta_k(JLS)\,O_k^q(\bm J),
\label{eq:stevens}
\end{equation}
where $\theta_k=\alpha_J,\beta_J,\gamma_J$ and $O_k^q$ are the Stevens operator equivalents. The harmonic form is useful for interpreting fitted parameters, but it need not represent the self-consistent $V_{kq}(r)$. Valence polarization and XC contributions can make the nonspherical potential change sign with radius. A more diffuse $4f$ orbital weights the outer region more strongly, changing the cancellation between contributions of opposite sign even when the potential is fixed.

\subsection{Atomic radial and angular matrix elements}

The atomic Dirac radial functions are written as large and small components $P_{a}(r)$ and $Q_{a}(r)$, normalized through $\int (P_a^2+Q_a^2)\,dr=1$. Here $a$ specifies a $4f_{5/2}$ or $4f_{7/2}$ orbital. The required radial matrix elements are
\begin{equation}
I^{kq}_{ab}=\int_0^\infty dr\,[P_a(r)P_b(r)+Q_a(r)Q_b(r)]\,V_{kq}(r).
\label{eq:radial}
\end{equation}
We combine the radial integrals, including the mixed $5/2$--$7/2$ term, with the atomic angular matrices from GRASP2018 \cite{grasp2018}. For the even-rank electric operators in the $4f$ shell, the large and small Dirac components have the same angular factors in our spherical-spinor convention. We therefore use the same angular matrix for both parts of Eq.~(\ref{eq:radial}). For screening, we retain the ground-$J$ multiplet, with at most $2J+1$ states to solve for each direction.

Dirac--Fock and semilocal atomic calculations give different spatial distributions of the $4f$ radial charge. Nonlocal Fock exchange cancels the occupied electron's self-Coulomb interaction, whereas residual self-interaction in LDA/GGA can leave $4f$ orbitals more diffuse. The explicit semilocal reference used below is scalar PBE, not a separate LDA calculation. The Dirac--Fock $4f_{5/2}$--$4f_{7/2}$ radial difference is a relativistic effect, distinct from the semilocal--Dirac--Fock localization difference.

\subsection{Single-ion energy, spectrum, and anisotropy}

The single-ion Hamiltonian is
\begin{equation}
H_{\rm ion}(\bm n)=H_{\rm at}+H_{\cf}
     +2\mu_B\bm B_{\ex}(\bm n)\cdot\bm S,
\label{eq:ham}
\end{equation}
where $H_{\rm at}$ contains the atomic multiplet energies and spin--orbit coupling, and $H_{\cf}$ comes from Eq.~(\ref{eq:radial}). We use the \emph{signed} electron-spin exchange-field convention $H_{\ex}=+2\mu_B\bm B_{\ex}\cdot\bm S$; $\bm B_{\ex}$ denotes the effective field entering this equation. Its direction relative to the Co magnetic moment must be specified from the collinear reference and cannot be inferred from the positive field magnitudes listed below. Within an isolated ground-$J$ multiplet, $\bm S=(g_J-1)\bm J$, so $H_{\ex}^{(J)}=+h\bm J\cdot\bm n$ with $h=2\mu_B B_{\ex}(g_J-1)$. This sign is used in both the ground-$J$ and atomic-CI implementations. For Nd and Sm we also use relativistic atomic configuration-interaction (CI) bases, allowing the crystal and exchange fields to mix different $J$ multiplets.

At temperature $T$ and exchange-field orientation $\bm n=(\sin\theta\cos\phi,\sin\theta\sin\phi,\cos\theta)$, the RE free energy is
\begin{equation}
F_R(\theta,\phi,T)=-k_BT\ln\Tr\exp[-H_{\rm ion}(\theta,\phi)/(k_BT)].
\label{eq:free}
\end{equation}
The anisotropy for a small tilt away from the $c$ axis is
\begin{equation}
K_{1,R}(T)=\frac12\left.\frac{\partial^2F_R}{\partial\theta^2}\right|_{\theta=0}
\label{eq:curv}
\end{equation}
The plane--axis free-energy difference is
\begin{equation}
\Delta F_R(T)=\min_\phi F_R(\pi/2,\phi,T)-F_R(0,0,T).
\label{eq:kr}
\end{equation}
The two quantities differ when fourth- and sixth-order angular terms are appreciable. Both are RE contributions; the Co anisotropy is treated separately.

With $B_{\ex}=0$, the atomic Hamiltonian gives the crystal-field splitting of the retained ionic multiplets. A separately specified $B_{\ex}$ produces exchange-split levels. The resulting atomic states also give magnetic moments and magnetic-dipole strengths proportional to $\sum_\alpha |\langle m|L_\alpha+2S_\alpha|0\rangle|^2$, allowing a comparison with spectroscopy. The angular free energy gives $K_{1,R}$, $\Delta F_R$, and the equilibrium direction; its temperature dependence follows from the level populations. Determining the total easy direction also requires the transition-metal anisotropy, which, like the exchange field, is not determined by the local crystal potential alone.

\begin{figure}[H]
\centering
\includegraphics[width=\linewidth]{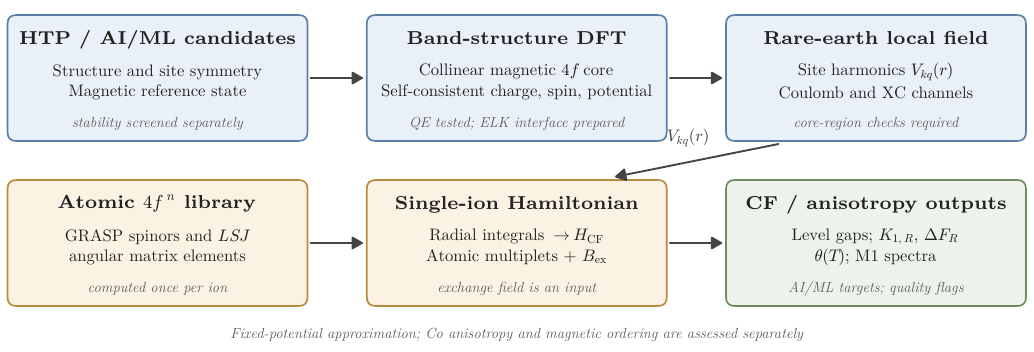}
\caption{Band-structure interface and anisotropy add-on for high-throughput and AI/ML screening. A collinear magnetic-$4f$-core calculation supplies the local Coulomb and XC potentials, which are projected onto site-symmetry harmonics. Reusable GRASP atomic spinors and angular matrices give the crystal-field matrix elements; a separately specified exchange field gives the magnetic splitting. Solving the single-ion Hamiltonian gives crystal-field levels, anisotropy, equilibrium directions, and magnetic-dipole transitions. These results and their sensitivity indicators can serve as AI/ML descriptors or targets. The present numerical tests use QE; an ELK potential interface requires separate validation.}
\label{fig:workflow}
\end{figure}

\section{Electronic-structure and atomic inputs}

We examined the nine compounds $R\Co_5$ with $R=$ Pr, Nd, Sm, Gd, Tb, Dy, Ho, Er, and Tm. The $4f$ ions are treated as nominally trivalent. The solid-state calculations use the hexagonal CaCu$_5$ structure, with the RE atom at the $1a$ site and Co at $2c$ and $3g$. For the nine-ion series we integrate the crystal-potential harmonics over $0\leq r\leq 4.5\,a_0$ in steps of $0.01\,a_0$. The Nd and Sm spectral calculations use separate potentials extending to $9\,a_0$; their reconstruction settings also differ.

The Co exchange fields are inferred from earlier collinear magnetic-core reversal energies, using $\Delta E_{\rm flip}=4\mu_B S B_{\ex}$ with Hund-rule spin $S$. Such finite reversals do not determine the relaxed small-angle exchange response. Table~\ref{tab:fields} specifies the fields and sign convention.

We calculated the isolated trivalent $4f^n$ ions with GRASP2018 \cite{grasp2018}, obtaining large and small Dirac radial components, $4f_{5/2}$ and $4f_{7/2}$ occupations, and reduced angular matrix elements. Direct integration reproduces the atomic radial moments reported by GRASP to the printed precision. For Nd and Sm, separate atomic configuration-interaction calculations retain 270 and 350 magnetic states, respectively, including excited $J$ multiplets of $4f^3$ and $4f^5$. These larger bases are used for spectroscopy and tests of excited-$J$ mixing.

Table~\ref{tab:qeprotocol} gives the conditions for the $9\,a_0$ Nd and Sm calculations. They differ in Co valence configuration, $k$ mesh, lattice constants, and smearing, and therefore cannot be treated as a matched series. The nine-ion $4.5\,a_0$ calculation is a separate reference, for which a common self-consistent protocol has not been established.

Neither calculation uses a Co Hubbard $U$. The RE pseudopotentials have frozen Hund-rule $4f^3$ and $4f^5$ spin cores of 3 and 5 $\mu_B$, respectively, whose spherical radial magnetization enters the valence exchange--correlation potential. 

\begin{table}[t]
\centering\small
\caption{Computational conditions for the independent $9\,a_0$ NdCo$_5$ and SmCo$_5$ potentials. Both use scalar-relativistic PBE, a magnetic $4f$ core, and no Co Hubbard term. The recommended wavefunction cutoffs for the respective Co pseudopotentials are 45 and 67 Ry; the 45 Ry Sm calculation requires a cutoff check. These conditions are not common to the nine-ion $4.5\,a_0$ series.}
\label{tab:qeprotocol}
\begin{tabular}{lcc}
\toprule
Input & NdCo$_5$ ($9\,a_0$) & SmCo$_5$ ($9\,a_0$)\\
\midrule
$a,c$ (\AA) & $5.0200,\ 3.9664$ & $5.0020,\ 3.9640$\\
$k$ mesh & $16\!\times\!16\!\times\!18$ & $6\!\times\!6\!\times\!7$\\
$E_{\mathrm{cut}}^{\psi}/E_{\mathrm{cut}}^{\rho}$ (Ry) & $45/480$ & $45/480$\\
Co ultrasoft pseudopotential valence & 9 electrons & 17 electrons\\
Smearing, Marzari--Vanderbilt (Ry) & $0.01$ & $0.02$\\
Co Hubbard $U$ & none & none\\
\bottomrule
\end{tabular}
\end{table}

Appendix~\ref{app:tests} tests the first-order Coulomb approximation, the Co treatment, exchange fields, and the XC-grid projection. The comparison in Table~\ref{tab:xcgrid} reveals substantial grid errors in the rank-4 and rank-6 XC terms. The reported spin-averaged anisotropies and spectra still use the \emph{grid-sampled potential}: the corrected XC terms have not been combined with the GRASP spinors. The Coulomb projections are unaffected by this XC-grid error.

\section{Results}

\subsection{Atomic radial localization and the local field}

\begin{table}[t]
\centering
\caption{Crystal-field coefficients $A_{kq}\langle r^k\rangle$ in K from the 4.5-$a_0$ radial profiles using the original scalar-PBE reference orbital. These are scalar-PBE coefficients, \emph{not} the directly integrated GRASP-spinor matrix elements. ``Average KS'' denotes the spin-averaged collinear Kohn--Sham potential; its grid-sampled rank-4 and rank-6 XC coefficients disagree with the atom-centred evaluation.}
\label{tab:cfp}
\small
\setlength{\tabcolsep}{5pt}
\begin{tabular}{llrrrr}
\toprule
$R$ & Potential & $A_{20}\langle r^2\rangle$ & $A_{40}\langle r^4\rangle$ & $A_{60}\langle r^6\rangle$ & $A_{66}\langle r^6\rangle$ \\
\midrule
Pr & Coulomb & -164.8 & -37.8 & 12.44 & 372.5 \\
Pr & avg. KS & 58.5 & -41.3 & 14.04 & 464.4 \\
Nd & Coulomb & -258.0 & -34.5 & 9.50 & 284.0 \\
Nd & avg. KS & -68.0 & -32.0 & 7.30 & 328.0 \\
Sm & Coulomb & -286.5 & -23.0 & 6.21 & 184.0 \\
Sm & avg. KS & -150.1 & -18.0 & 0.79 & 186.5 \\
Gd & Coulomb & -322.8 & -18.6 & 4.88 & 141.0 \\
Gd & avg. KS & -207.9 & -7.7 & -2.89 & 132.8 \\
Tb & Coulomb & -310.9 & -28.8 & 9.38 & 250.3 \\
Tb & avg. KS & -124.4 & -22.1 & 6.29 & 305.2 \\
Dy & Coulomb & -327.3 & -24.6 & 8.18 & 212.6 \\
Dy & avg. KS & -163.7 & -17.0 & 5.64 & 224.6 \\
Ho & Coulomb & -368.4 & -23.0 & 6.77 & 180.2 \\
Ho & avg. KS & -217.8 & -11.6 & -0.69 & 194.8 \\
Er & Coulomb & -340.2 & -20.7 & 6.60 & 167.8 \\
Er & avg. KS & -203.8 & -11.8 & 5.91 & 129.3 \\
Tm & Coulomb & -347.2 & -18.7 & 6.02 & 147.1 \\
Tm & avg. KS & -223.9 & -19.0 & 12.56 & 113.7 \\
\bottomrule
\end{tabular}
\end{table}

A separate calculation with common settings across the series (Appendix~\ref{app:tests}) gives Coulomb $A_{20}\langle r^2\rangle=-210.2$ K for Nd and $-264.7$ K for Sm, compared with $-258.0$ and $-286.5$ K in Table~\ref{tab:cfp}. The deviations are 22.7\% and 8.2\%, respectively; the independent $A_{66}\langle r^6\rangle$ differs by 1.1\% for Nd and 8.3\% for Sm. Changes in lattice parameters, Co pseudopotential, $k$ mesh, and potential reconstruction cannot be separated in this comparison. These alternative coefficients have not been used to recalculate the GRASP anisotropies or spectra.

\begin{figure}[t]
\centering
\includegraphics[width=.83\linewidth]{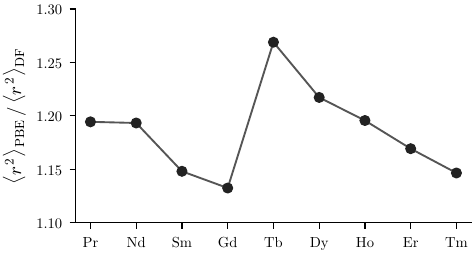}
\caption{Second radial moment of the scalar-PBE reference orbital used in the pseudopotential relative to the trivalent GRASP Dirac--Fock moment. The calculations have different atomic reference configurations. The systematic increase of the PBE moments is consistent with incomplete self-interaction cancellation in the semilocal approximation; the plotted ratio is not a controlled self-interaction correction.}
\label{fig:rad}
\end{figure}

For all nine ions, the scalar-PBE reference orbital has a second radial moment 13--27\% larger than the corresponding trivalent GRASP Dirac--Fock moment. This difference exceeds the $4f_{5/2}$--$4f_{7/2}$ radial splitting within Dirac--Fock. The GRASP second moments plotted in Fig.~\ref{fig:rad} are 5--8\% larger than the tabulated nonrelativistic Hartree--Fock values used in earlier CFT calculations \cite{freeman1962,radwanski1986}. Because the atomic reference configurations also differ, this comparison does not isolate the effect of self-interaction.

The calculated $V_{kq}(r)$ do not generally follow the harmonic form $A_{kq}r^k$. In NdCo$_5$, the spin-averaged rank-2 potential changes sign with radius, so the more diffuse scalar-PBE orbital samples greater cancellation than the GRASP spinor. This radial cancellation changes the crystal-field matrix elements and anisotropy without changing the potential.

\begin{figure}[t]
\centering
\includegraphics[width=.89\linewidth]{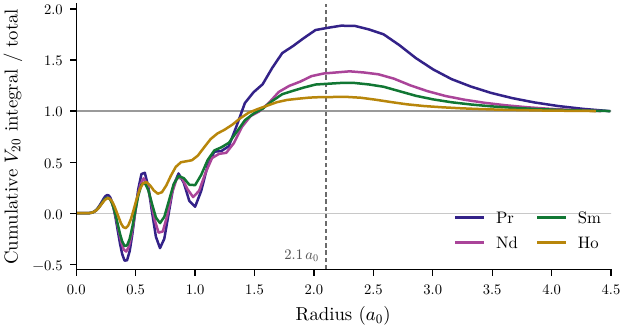}
\caption{Cumulative, directly integrated $k=2$ crystal-field matrix element for four $R\Co_5$ compounds with the spin-averaged QE potential and the individual GRASP Dirac radial functions. Each curve is divided by its signed $4.5\,a_0$ endpoint value. The dashed vertical line at $2.1\,a_0$ indicates a representative RE local-potential smoothing radius, not an all-electron matching boundary common to every dataset. Values exceeding one reflect cancellation by the outer radial region.}
\label{fig:radialshare}
\end{figure}

To see how different radial regions contribute to the crystal-field matrix element, we compare the integral inside $r_c$ with the total integral:
\begin{equation}
 C_{kq}(r_c)=\frac{\int_0^{r_c}dr\,W_{kq}(r)}{\int_0^{r_{\max}}dr\,W_{kq}(r)},\quad
 W_{kq}(r)=V_{kq}(r)\sum_{ab}\Gamma^k_{ab}
 \left[P_a(r)P_b(r)+Q_a(r)Q_b(r)\right],
 \label{eq:core-share}
\end{equation}
where the $\Gamma^k_{ab}$ are the atomic angular coefficients for the selected ground-$J$ matrix and $r_{\max}=4.5\,a_0$ for the series. With the spin-averaged rank-2 potential, the inner-to-total ratio at $r_c=2.1\,a_0$ is $1.81$ for Pr, $1.37$ for Nd, $1.26$ for Sm, and $1.14$ for Ho. A ratio above unity means that the outer region contributes with the opposite sign; it does not itself measure pseudopotential error. Figure~\ref{fig:radialshare} shows this cancellation. The local potential must be checked against an all-electron reconstruction before quantitative anisotropy can be inferred.

\begin{figure}[t]
\centering
\includegraphics[width=.88\linewidth]{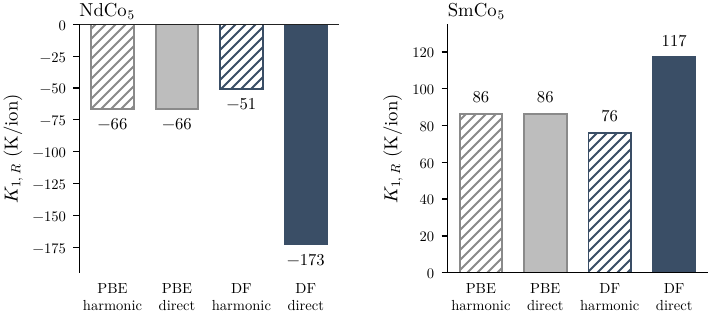}
\caption{Matched orbital--potential test using the identical spin-averaged $4.5\,a_0$ QE profiles and ground-$J$ angular matrices for Nd and Sm. ``PBE'' denotes the scalar atomic reference orbital and ``DF'' the separate Dirac--Fock radial functions. A PBE-normalized harmonic representation agrees with direct PBE integration by construction. The difference between the two DF columns isolates the radial shape of the solid-state crystal field at fixed cutoff and atomic wavefunction. All results are local $4f$ curvatures with fixed input exchange fields.}
\label{fig:shape}
\end{figure}

Figure~\ref{fig:shape} compares four calculations using the same $4.5\,a_0$ spin-averaged potential, exchange field, and atomic angular matrices. Direct integration with the scalar-PBE reference orbital gives $K_{1,R}=-66.4$ K/Nd and $+86.4$ K/Sm; the PBE-normalized harmonic form agrees by construction. Retaining these harmonic coefficients but substituting Dirac--Fock spinors gives $-50.6$ and $+76.1$ K/ion. Direct integration with the same Dirac--Fock spinors instead gives $-172.6$ and $+117.2$ K/ion. The large Nd difference is caused by the radial shape of the potential sampled by the localized orbital, not by relativistic radial splitting.

The $9\,a_0$ atomic-CI calculations also use a larger atomic basis and different potential reconstruction, so they are compared separately. They give Coulomb local curvatures of $-171.6$ K/Nd and $+176.7$ K/Sm, and spin-averaged values of $-206.4$ and $+142.1$ K/ion. Comparison with the original scalar-reference harmonic values ($-133.0$, $-49.2$ K/Nd; $155.4$, $91.1$ K/Sm) thus changes several inputs and does not isolate the radial-shape effect. Within the direct calculation, replacing separate Dirac spinors by a common radial function changes the Nd Coulomb curvature by about $0.8$ K/ion and the Sm curvature by about $1.5$ K/ion, both much less than the changes caused by the potential construction.

\subsection{\texorpdfstring{Anisotropy through the $R\Co_5$ series}{Anisotropy through the RCo5 series}}

Table~\ref{tab:series} compares all nine compounds in the ground-$J$ approximation using directly integrated $4.5\,a_0$ profiles and the exchange fields of Table~\ref{tab:fields} at $4.2$ K. For these crystal potentials, the sign of $\Delta F_R$ favors the basal plane for Pr, Nd, Tb, Dy, and Ho, and the $c$ axis for Sm, Er, and Tm. For an ideal Gd$^{3+}$ $^8S_{7/2}$ Hund state, all first-order Stevens factors vanish and the calculated $K_1$ is zero to numerical precision. The GRASP ground-state tensor instead gives about $-0.42$ K/Gd with the grid-sampled averaged-KS potential. This residual comes from departures from the pure $L=0$ tensor and is too small relative to the local-potential uncertainty to resolve as a physical anisotropy.

\begin{table}[t]
\centering
\caption{Calculated RE contribution to the plane--axis free energy and small-angle anisotropy. Units are K per $R$ ion at $4.2$ K. Direct $4.5\,a_0$ radial integration; ground-$J$ basis and fixed Co exchange fields. ``Average'' is the grid-sampled spin-averaged KS potential; the higher-rank XC part is not converged against an atom-centred calculation. The table gives reproducible input-dependent model values rather than corrected XC predictions. The Co magnetocrystalline anisotropy is not included.}
\label{tab:series}
\small
\setlength{\tabcolsep}{5.5pt}
\begin{tabular}{lrrrr}
\toprule
$R$ & $\Delta F_R$ (Coul.) & $\Delta F_R$ (average) & $K_{1,R}$ (average) & $\langle r^2\rangle_{\DF}\;(a_0^2)$\\
\midrule
Pr & -202.7 & -133.5 & -821.5 & 1.168\\
Nd & -102.4 & -81.6 & -172.6 & 1.070\\
Sm & +183.6 & +147.3 & +117.2 & 0.939\\
Gd & -0.7 & -0.4 & -0.4 & 0.832\\
Tb & -336.4 & -285.3 & -479.5 & 0.801\\
Dy & -359.5 & -290.7 & -670.6 & 0.768\\
Ho & -148.7 & -142.4 & -996.1 & 0.735\\
Er & +140.2 & +121.9 & +86.7 & 0.706\\
Tm & +244.6 & +240.1 & +111.9 & 0.678\\
\bottomrule
\end{tabular}
\end{table}

\begin{figure}[t]
\centering
\includegraphics[width=.93\linewidth]{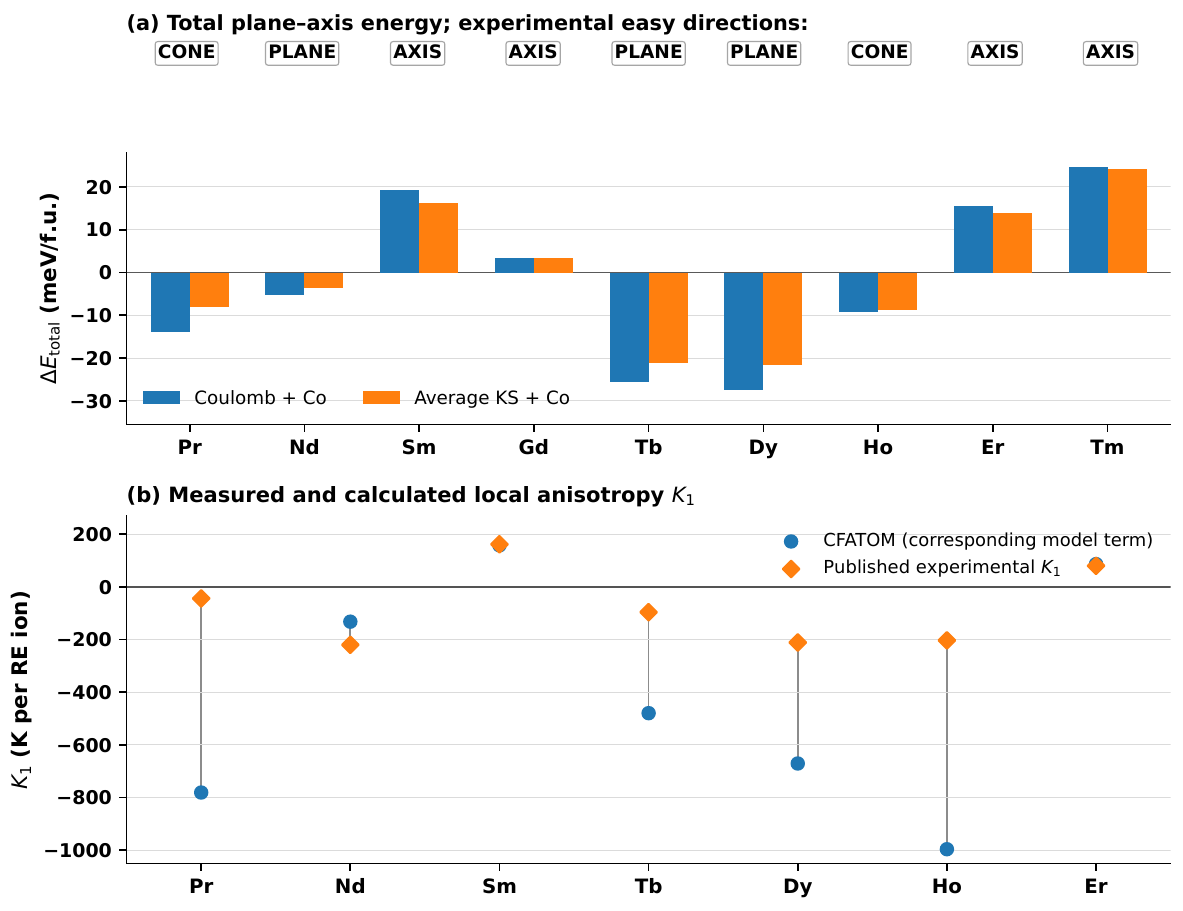}
\caption{Low-temperature anisotropy of $R\Co_5$. (a) Calculated total plane--axis energies $E(\bm M\perp c)-E(\bm M\parallel c)$ at $4.2$ K, adding a common $3.5$~meV/f.u. easy-axis Co contribution to the RE free energies. The labels give experimental easy directions of the whole compounds \cite{liu2021,kumar2020}. (b) Comparison of numerical anisotropy coefficients $K_1$ (points), not plane--axis energies. The model includes Co for Pr, Nd, and Sm; the Tb, Dy, Ho, and Er values refer to the RE contribution because the published estimates isolate that sublattice. The Sm bulk experimental value corresponds to $26$~MJ/m$^3$ at $4$ K. The separation of Co and RE contributions is not established uniformly for the older Pr and Nd measurements. Experimental compositions, numbers, and sources are given in Table~\ref{tab:K1experiment}. The calculated spin-averaged KS results retain uncertainty from the high-rank XC potential.}
\label{fig:series}
\end{figure}

For the spin-averaged potential at $4.2$ K, $K_{1,R}=-821.5$ K/Pr and $-996.1$ K/Ho, whereas the plane--axis free-energy differences are only $-133.5$ and $-142.4$ K/ion (Fig.~\ref{fig:series}). The spectral analysis below relates this difference to the transverse response of low-lying levels; the Nd and Sm spectral calculations also include excited $J$ multiplets.

To compare the calculated RE anisotropy with measured easy directions, we add a common $+3.5$~meV/f.u. easy-axis Co contribution for all nine compounds and form $\Delta E_{\rm tot}=k_B\Delta F_R+3.5$~meV/f.u., where $\Delta F_R$ is expressed in kelvin per RE ion (one ion per formula unit). At $4.2$~K, both crystal-potential choices then favor the $c$ axis in Sm, Gd, Er, and Tm and the basal plane in Nd, Tb, and Dy, consistent with the experimental low-temperature directions \cite{liu2021,kumar2020}. Pr and Ho remain basal-plane states in this comparison, whereas experiment gives easy cones; the sign of the plane--axis difference alone does not distinguish a cone from an axis or plane minimum. The common Co term is a screening approximation, not an independently calculated Co anisotropy for every compound. The spin-averaged columns also retain the high-rank XC-grid uncertainty.

Experimental $K_1$ must be compared with the local curvature, not with $\Delta F_R$, the plane--axis energy difference. Higher-order crystal-field terms make these quantities different. To obtain a simple total $K_1$ we take the Co contribution to be $E_{\Co}(\theta)=3.5\sin^2\theta$ meV/f.u., so that $K_{1,\mathrm{tot}}=K_{1,R}+40.6$ K per formula unit when energies are expressed in kelvin. This extra assumption specifies the angular form of the common Co term, rather than just its plane--axis energy.

The experimental low-temperature $K_1$ coefficients compiled for the $R\Co_5$ family are given in Table~\ref{tab:K1experiment} \cite{irkhin1998}. The measurements involve different compositions. The heavy-RE values refer to inferred RE contributions in Co-rich samples, not stoichiometric $R\Co_5$. For Pr and Nd, the Co subtraction is not reported consistently, so the total comparison is indicative. A separate bulk SmCo$_5$ measurement gives approximately $26$ MJ/m$^3$ at $4$ K \cite{liu2021}, or $162$ K per formula unit at the volume used here.

\begin{table}[ht]
\centering
\caption{Low-temperature anisotropy magnitude compared with experiment. All $K_1$ values are in K per RE ion (one per formula unit). The two calculated columns use the spin-averaged KS ground-$J$ result of Table~\ref{tab:series}; the total adds $3.5$ meV/f.u. ($40.6$ K) from Co as a $\sin^2\theta$ term. Published low-temperature coefficients and compositions come from the compilation in Ref.~\cite{irkhin1998}; heavy-RE values are RE-sublattice estimates for the stated Co-rich compounds. Sm additionally has the bulk experimental $K_1\simeq26$ MJ/m$^3$ ($162$ K/f.u.) in Ref.~\cite{liu2021}. The older Pr and Nd data do not establish a uniform Co subtraction. No comparable low-temperature magnitudes were identified here for Gd and Tm.}
\label{tab:K1experiment}
\small
\setlength{\tabcolsep}{4.3pt}
\begin{tabular}{lrrrl}
\toprule
RE & $K_{1,R}^{\mathrm{calc}}$ & $K_{1,\mathrm{tot}}^{\mathrm{calc}}$ & Published $K_1$ & Sample / experimental quantity \\
\midrule
Pr & $-821.5$ & $-780.9$ & $-44$ & PrCo$_5$, reported low-$T$ coefficient \\
Nd & $-172.6$ & $-132.0$ & $-220$ & NdCo$_5$, reported coefficient \\
Sm & $+117.2$ & $+157.8$ & $+190;\ +162$ & SmCo$_5$, RE estimate; bulk at 4 K \\
Gd & $-0.4$ & $+40.2$ & --- & no matched low-$T$ magnitude \\
Tb & $-479.5$ & $-438.9$ & $-96$ & TbCo$_{5.1}$, RE contribution \\
Dy & $-670.6$ & $-630.0$ & $-211$ & DyCo$_{5.2}$, RE contribution \\
Ho & $-996.1$ & $-955.5$ & $-203$ & HoCo$_{5.2}$, RE contribution \\
Er & $+86.7$ & $+127.3$ & $+80$ & ErCo$_6$, RE contribution \\
Tm & $+111.9$ & $+152.5$ & --- & no matched low-$T$ magnitude \\
\bottomrule
\end{tabular}
\end{table}

The total SmCo$_5$ $K_1$ from the present series is $158$ K/f.u., close to the measured $162$ K/f.u.; the independent experimental estimate of the RE part is larger than our calculated $117$ K/Sm. For Er, the calculated RE coefficient, $87$ K/ion, is close to the reported $80$ K/ion, although the measured sample was Co rich. By contrast, the negative local curvature is much too large in Pr and in the heavy RE compounds Tb, Dy, and Ho. For Nd the nominal total curvature is less negative than the reported value. Agreement in easy direction does not imply agreement in $K_1$. Low-lying atomic levels can make the negative curvature large, and its magnitude depends on the input crystal potential. The uncorrected high-rank XC terms and the experimental sample compositions remain additional sources of uncertainty.

\subsection{Matched comparison with a traditional single-ion model}
\label{sec:radwanski_comparison}

The single-ion calculation of Ref.~\cite{radwanski1986} used the Hund-rule ground multiplet, the Hartree--Fock value of $\langle r^2\rangle$ from Ref.~\cite{freeman1962}, one lattice coefficient $A_{20}=-750$~K~\AA$^{-2}$, and the same spin exchange field $B_{\ex}=150$~T for the entire series. We reproduced this Hamiltonian in our ground-$J$ diagonalizer, retaining only the second-rank crystal-field term and the exchange interaction. The zero-temperature plane--axis energies agree with all nine entries of Table~2 in Ref.~\cite{radwanski1986} to within 1~K/ion, the precision of the published values. This agreement checks the angular normalization and exchange-field convention of our ground-$J$ solver in the rank-2 limit.

At the same 150~T exchange field, Table~\ref{tab:radmatch} compares this model with the directly integrated QE--GRASP crystal field. The latter includes rank-4 and rank-6 terms and uses a different atomic radial reference, so their effects cannot be separated. The last column changes only the exchange field, replacing 150~T with the compound-dependent screening inputs. All columns report the same zero-temperature observable $K_R=E_R(\mathbf n\perp c)-E_R(\mathbf n\parallel c)$, without the Co contribution. This differs from the $4.2$ K free energy in Table~\ref{tab:series}, particularly for ions with low-lying levels.

\begin{table}[H]
\centering\small
\caption{Matched zero-temperature RE plane--axis energies in K per ion. The first column reproduces Table~2 of Ref.~\cite{radwanski1986}; the original two-parameter model is independently reproduced to within 1~K/ion. Columns 2 and 3 use directly integrated spin-averaged QE--GRASP crystal fields with, respectively, the same 150~T field and the compound-dependent working fields. The Co anisotropy is excluded. The compound-specific column is evaluated at $T=0$, whereas the ``average'' column of Table~\ref{tab:series} is at $4.2$ K; their small differences reflect the thermal population of low-energy levels. The QE--GRASP columns retain the high-rank XC-grid limitation.}
\label{tab:radmatch}
\begin{tabular}{lrrr}\toprule
$R$ & Ref.~\cite{radwanski1986} (1986) & QE--GRASP, 150 T & QE--GRASP, $B_{\ex}^{(R)}$ \\\midrule
Pr & $-116$ & $-71.8$ & $-129.9$ \\
Nd & $-74$ & $-81.4$ & $-81.6$ \\
Sm & $+108$ & $+139.9$ & $+147.3$ \\
Gd & $0$ & $-0.4$ & $-0.4$ \\
Tb & $-160$ & $-287.3$ & $-285.3$ \\
Dy & $-154$ & $-279.6$ & $-289.3$ \\
Ho & $-58$ & $-128.5$ & $-142.4$ \\
Er & $+55$ & $+119.8$ & $+121.9$ \\
Tm & $+123$ & $+176.8$ & $+243.0$ \\\bottomrule
\end{tabular}
\end{table}

The reorientation analysis of Ref.~\cite{radwanski1986} included a Co anisotropy of 47~K per formula unit. The 7.4~MJ/m$^3$ YCo$_5$ reference used in our conditional angular test corresponds to 44--46~K/f.u. for the available $R\Co_5$ volumes. The Co terms are of similar magnitude and cannot explain the differences between the RE results in Table~\ref{tab:radmatch}. Neither uses a material-specific, temperature-dependent Co anisotropy or a fully relaxed $4f$--Co exchange response.

\subsection{Spectral origin of the local anisotropy}
\label{sec:spectralcurvature}

The local curvature measures the energy cost of a small tilt of the exchange field away from the $c$ axis. In the ground-$J$ Hamiltonian $H=H_{\cf}+h\mathbf J\cdot\mathbf n$ with $h=2\mu_BB_{\ex}(g_J-1)$, its zero-temperature curvature at the $c$ axis is
\begin{equation}
 K_1(0)=-\frac{h}{2}\langle0|J_z|0\rangle
       -h^2\sum_{n>0}\frac{|\langle0|J_x|n\rangle|^2}{E_n-E_0}.
 \label{eq:spectralK1}
\end{equation}
The states and energies refer to the Hamiltonian with the exchange field along $c$. The second term is its transverse response. In the ground-$J$ calculations the first excitation accounts for at least $99.99\%$ of that term for all nine spin-averaged potentials. A small gap can thus produce a large negative $K_1$ without a comparably large plane--axis energy difference.

\begin{figure}[t]
\centering
\includegraphics[width=.88\linewidth]{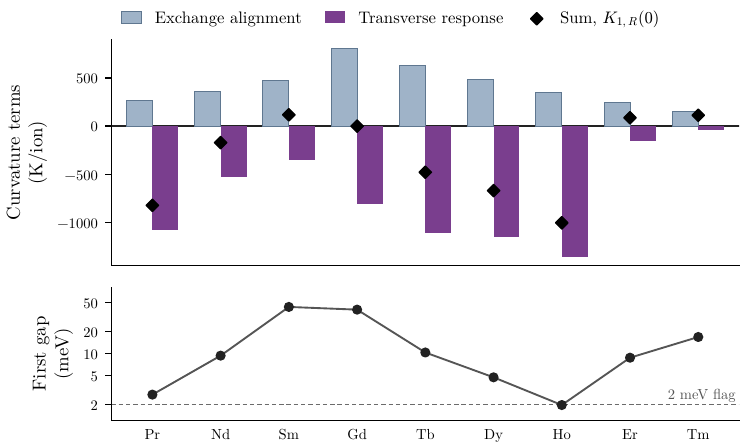}
\caption{Contributions to the $T=0$ local anisotropy for the nine spin-averaged-potential ground-$J$ models at their respective input exchange fields. The positive exchange-alignment term and negative transverse-response term largely cancel; black points are their sum. The lower panel shows the first excitation with the field along $c$. The dashed $2$ meV line is an illustrative screening flag, not a universal validity threshold.}
\label{fig:k1spectral}
\end{figure}

For PrCo$_5$, the spin-averaged potential gives a first gap of $2.71$ meV and $K_1(4.2\,\mathrm K)=-821.5$ K/ion. The Coulomb potential gives a $0.116$ meV gap and a $T=0$ curvature of about $-2.52\times10^4$ K/ion, falling to about $-4.10\times10^3$ K/ion at $4.2$ K. The spectral expression agrees with finite-temperature free-energy differentiation. Figure~\ref{fig:k1spectral} and the Supplemental Material give the gaps and transverse responses for the full series.

\subsection{Conditional thermal minima and comparison with experiment}
\label{sec:conditional_thermal}

\begin{figure}[H]
\centering
\includegraphics[width=.43\linewidth]{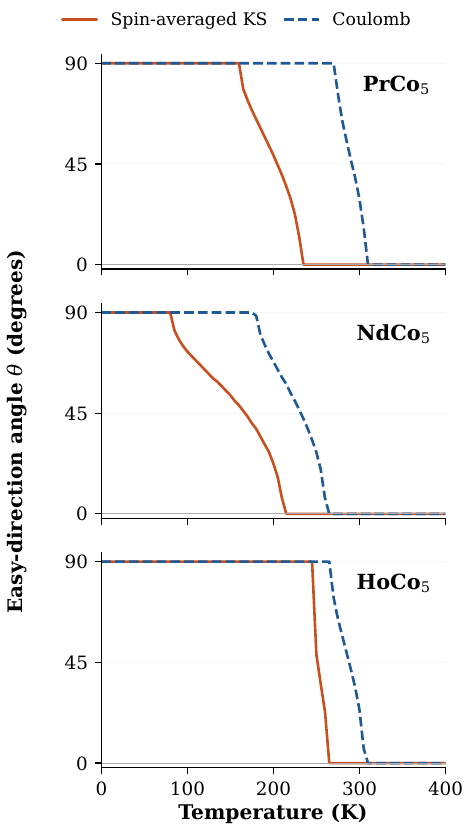}
\caption{Conditional equilibrium easy-direction angle $\theta(T)$ for PrCo$_5$, NdCo$_5$, and HoCo$_5$. The model combines the RE ground-$J$ free energy with a temperature-independent YCo$_5$ reference easy-axis anisotropy of $7.4$~MJ/m$^3$. The compound-dependent exchange fields are held fixed, and the RE and Co directions rotate together. Solid curves use the spin-averaged KS crystal-field potential; dashed curves use the Coulomb crystal-field potential. The $c$ axis corresponds to $0^\circ$ and the basal plane to $90^\circ$. Boundaries are determined on a 5-K temperature grid.}
\label{fig:thetaT}
\end{figure}

We find the equilibrium magnetization direction by minimizing the angular free energy at each temperature. We add a temperature-independent Co easy-axis contribution of $7.4$~MJ/m$^3$, transferred from YCo$_5$, and keep the $4f$--Co exchange fields fixed. Here $\theta=90^\circ$ denotes the basal plane, $\theta=0^\circ$ the $c$ axis, and intermediate angles an easy-cone state. The RE and Co moments are constrained to rotate together. Figure~\ref{fig:thetaT} gives $\theta(T)$ for PrCo$_5$, NdCo$_5$, and HoCo$_5$; Table~\ref{tab:reorientation_comparison} compares the corresponding boundaries with experiment. These boundaries follow from the fixed-field model; the temperature dependence of $B_{\ex}$ and the Co anisotropy has not been calculated.

\begin{table}[H]
\centering\small
\caption{Observed spin reorientation compared with the conditional fixed-input calculation. Experimental directions and transition intervals are summarized from Refs.~\cite{liu2021,kumar2020}; the exact ranges depend on stoichiometry and sample conditions. The calculated intervals use a fixed transferred Co term and temperature-independent exchange fields (average-KS / Coulomb potentials). A dash indicates no cone--axis transition below 600~K.}
\label{tab:reorientation_comparison}
\setlength{\tabcolsep}{4pt}
\begin{tabularx}{\linewidth}{lXlX}\toprule
Compound & Experiment & Model, 4.2 K & Model angular change (K) \\\midrule
PrCo$_5$ & Cone $23^\circ$ at 4.2 K; axis above $\sim110$ K & plane & Plane--cone 165/275; cone--axis 235/310 \\
NdCo$_5$ & Plane below 240 K; cone 240--290 K; axis above 290 K & plane & Plane--cone 85/180; cone--axis 215/265 \\
TbCo$_5$ & Plane to cone near 365 K; axis above $\sim450$ K & plane & No transition below 600 K \\
DyCo$_5$ & Plane to cone near 325 K; axis above $\sim367$ K & plane & No transition below 600 K \\
HoCo$_5$ & Cone $\sim42^\circ$ at 4.2 K; axis above $\sim200$ K & plane & Plane--cone 250/270; cone--axis 265/310 \\\bottomrule
\end{tabularx}
\end{table}

\clearpage

All three compounds show plane--cone--axis sequences in the fixed-input calculation, with transition boundaries different from experiment. For NdCo$_5$, the Coulomb calculation enters the cone at 180 K and reaches the $c$ axis at 265 K, compared with experimental boundaries near 240 and 290 K. The spin-averaged potential shifts the boundaries further down to 85 and 215 K. The NdCo$_5$ sequence is correct, but the cone begins at too low a temperature. In PrCo$_5$ and HoCo$_5$, the model starts in the basal plane, whereas the measured low-temperature states are cones. For TbCo$_5$ and DyCo$_5$, the model gives no reorientation below 600 K; SmCo$_5$, GdCo$_5$, ErCo$_5$, and TmCo$_5$ remain easy-axis compounds in the model. The spin-averaged curves retain the high-rank XC-grid uncertainty described in Appendix~\ref{app:xcgrid}. Additional angular-minimum and exchange-field sensitivity checks are given in the Supplemental Material.

\subsection{\texorpdfstring{Crystal-field levels in SmCo$_5$}{Crystal-field levels in SmCo5}}

The SmCo$_5$ atomic Hamiltonian gives both zero-field crystal-field levels and exchange-split excitations. The Sm$^{3+}$ $4f^5$ ground term is $^6H_{5/2}$; in hexagonal symmetry its zero-field ground-$J$ manifold contains three Kramers doublets. We use the full-precision $9\,a_0$ potential, separate GRASP $4f_{5/2}$ and $4f_{7/2}$ radial functions, and the 350-state atomic-CI Hamiltonian to calculate the levels in Table~\ref{tab:smlevels}:
\begin{table}[H]
\centering
\caption{Calculated low-energy Sm$^{3+}$ levels in SmCo$_5$ (meV), relative to the ground state. The zero-exchange entries are the three Kramers doublets; the $391$ T entries are the lowest six exchange-split levels of the same atomic Hamiltonian for the $c$-axis exchange field. All numbers are computed, not fitted to neutron data.}
\label{tab:smlevels}
\small
\begin{tabular}{lcc}
\toprule
& Coulomb potential & Spin-averaged KS\\
\midrule
$B_{\ex}=0$: lowest doublet & 0.00 & 0.00\\
\phantom{$B_{\ex}=0$:} second doublet & 13.70 & 10.65\\
\phantom{$B_{\ex}=0$:} third doublet & 19.41 & 15.22\\
\midrule
$B_{\ex}=391$ T: level 1 & 0.00 & 0.00\\
\phantom{$B_{\ex}=391$ T:} level 2 & 37.61 & 34.03\\
\phantom{$B_{\ex}=391$ T:} level 3 & 70.02 & 66.01\\
\phantom{$B_{\ex}=391$ T:} level 4 & 100.87 & 95.54\\
\phantom{$B_{\ex}=391$ T:} level 5 & 130.34 & 125.54\\
\phantom{$B_{\ex}=391$ T:} level 6 & 158.34 & 155.76\\
\bottomrule
\end{tabular}
\end{table}

\begin{figure}[t]
\centering
\includegraphics[width=.93\linewidth]{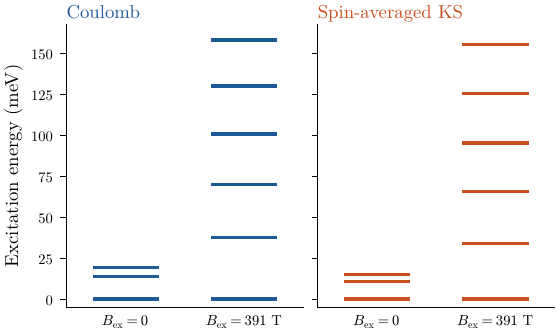}
\caption{Lowest Sm$^{3+}$ levels from the 350-state atomic-CI Hamiltonian with Coulomb and spin-averaged KS crystal-field potentials. At zero exchange field the plotted levels are Kramers doublets. With $B_{\mathrm{ex}}=391$ T along the $c$ axis, the levels are exchange-split. The comparison separates the crystal-field splitting from the exchange-field contribution to the excitation energies.}
\label{fig:smlevels}
\end{figure}

At the original working field of $391$ T (Fig.~\ref{fig:smlevels}), the 350-state calculation gives local $K_{1,R}=176.7$ K/Sm with the Coulomb potential and $142.1$ K/Sm with the spin-averaged KS potential. The plane--axis differences are $237.0$ and $185.9$ K/Sm, respectively. Neutron measurements report intra- and intermultiplet features near $31$ and $167$ meV \cite{tils1999,passos2025Sm}. The higher-energy line probes the excited $J=7/2$ manifold, which is absent from the ground-$J$ Stevens model.

\begin{figure}[t]
\centering
\includegraphics[width=.43\linewidth]{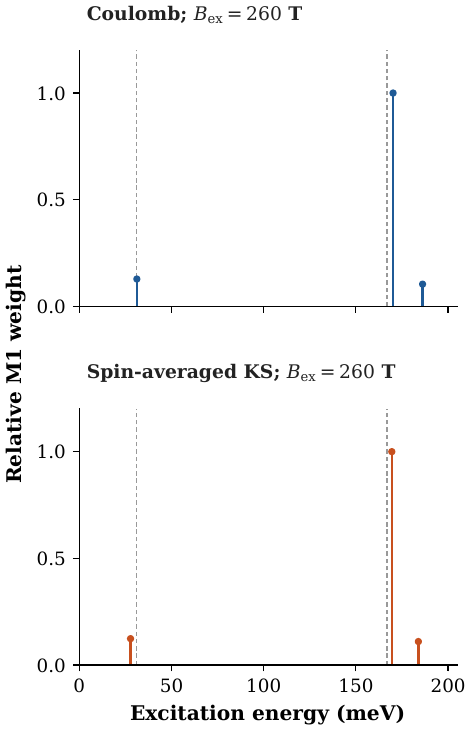}
\caption{Calculated SmCo$_5$ magnetic-dipole stick spectra from the 350-state atomic-CI Hamiltonian at the neutron-inferred exchange field $B_{\mathrm{ex}}=260$ T. Upper panel: Coulomb crystal-field potential; lower panel: spin-averaged KS potential. Dashed lines mark measured features near $31$ and $167$ meV. Dipole strengths are normalized independently in each panel; instrumental resolution, form factors, and thermal populations are not included.}
\label{fig:sm-field}
\end{figure}

We then diagonalized the same 350-state Hamiltonian at the neutron-inferred exchange field $B_{\ex}=260$ T instead of $391$ T, without changing the crystal field. Table~\ref{tab:smfield} and Fig.~\ref{fig:sm-field} give the dipole-active energies. The Coulomb potential yields a low-energy line at $31.24$ meV and an excited-multiplet line at $170.19$ meV; the spin-averaged KS potential gives $27.82$ and $169.52$ meV. At $391$ T the high-energy spin-averaged line is $187.11$ meV. The agreement with experiment depends on the neutron-inferred exchange field. The intensities are atomic dipole strengths, not instrument-convolved neutron cross sections.

To quantify this field dependence, we also diagonalized the same 350-state Hamiltonian at $373.7$ T, the independent collinear $4f$-reversal field. With the \emph{same} $9\,a_0$ Coulomb potential, the low-energy and excited-multiplet lines move to $36.84$ and $185.46$ meV; the spin-averaged potential gives $33.28$ and $184.80$ meV (Table~\ref{tab:smfield}). The $373.7$ T field is a finite-reversal estimate, not a relaxed small-angle response; the crystal potential was held fixed. Relative to the neutron-inferred $260$ T field, the calculated transitions shift above the observed features.

\begin{table}[t]
\centering
\caption{Magnetic-dipole-active SmCo$_5$ excitations from the full 350-state GRASP atomic-CI calculation using the same full-precision $9\,a_0$ QE potential. The high-energy entry is the strongest excited-multiplet line, not necessarily the second eigenvalue. Only the Coulomb/KS potential choice and $B_{\ex}$ vary; the atomic basis and other inputs remain fixed. The $373.7$~T rows are diagonalizations at the independent collinear reversal field; the crystal potential is unchanged and the high-rank XC correction is not included. Approximate experimental energies from Refs.~\cite{tils1999,passos2025Sm}.}
\label{tab:smfield}
\small
\begin{tabular}{lrrr}
\toprule
Potential & $B_{\ex}$ (T) & Lower line (meV) & Excited-multiplet line (meV) \\
\midrule
Coulomb & 260 & 31.24 & 170.19 \\
Average KS & 260 & 27.82 & 169.52 \\
Coulomb & 373.7 & 36.84 & 185.46 \\
Average KS & 373.7 & 33.28 & 184.80 \\
Average KS & 391 & 34.03 & 187.11 \\
Measured & --- & $\sim31$ & $\sim167$ \\
\bottomrule
\end{tabular}
\end{table}

The anisotropy also depends on the exchange field. At $260$ T, the Coulomb and spin-averaged local $K_{1,R}$ are $145.9$ and $121.4$ K/Sm; at $391$ T they are $176.7$ and $142.1$ K/Sm. For the SmCo$_5$ formula-unit volume $85.89\,\text{\AA}^3$, $1$ K/Sm corresponds to $0.161$ MJ/m$^3$. The spin-averaged $260$ T RE contribution is therefore $19.5$ MJ/m$^3$. Adding a transferred YCo$_5$ Co anisotropy of $7.4$ MJ/m$^3$ gives $26.9$ MJ/m$^3$, close to the reported low-temperature SmCo$_5$ $K_1$ of about $26$ MJ/m$^3$ \cite{liu2021}. The Coulomb estimate is $30.9$ MJ/m$^3$. With the alternative common Co contribution of $3.5$~meV/f.u. used in Fig.~\ref{fig:series} (equivalent to $6.53$~MJ/m$^3$ for the SmCo$_5$ volume), the corresponding spin-averaged and Coulomb totals become $26.0$ and $30.0$~MJ/m$^3$. These are conditional totals: the Co anisotropy may differ from YCo$_5$, and the $260$ T field comes from experiment. In particular, the spin-averaged total is not a converged high-rank XC result.

Excited-$J$ mixing contributes to Sm anisotropy. The $^6H_{5/2}$ manifold has no diagonal rank-6 Stevens operator, but rank-6 terms act through coupling to $J=7/2$ and higher states. Comparing the full-CI results with the original scalar-reference harmonic coefficients changes Coulomb and spin-averaged $K_1$ by about $21$ and $51$ K/Sm, respectively. This comparison changes the orbital reference and radial cutoff together; Fig.~\ref{fig:shape} isolates those effects at fixed cutoff in the ground-$J$ model. Replacing the two relativistic radial functions by a common function within the same atomic state changes $K_1$ by only about $1$ K/Sm. The excited-$J$ states are needed to describe the observed intermultiplet transition.

\subsection{\texorpdfstring{NdCo$_5$: benchmark of the Hamiltonian and its inputs}{NdCo5: benchmark of the Hamiltonian and its inputs}}

\begin{figure}[t]
\centering
\includegraphics[width=.43\linewidth]{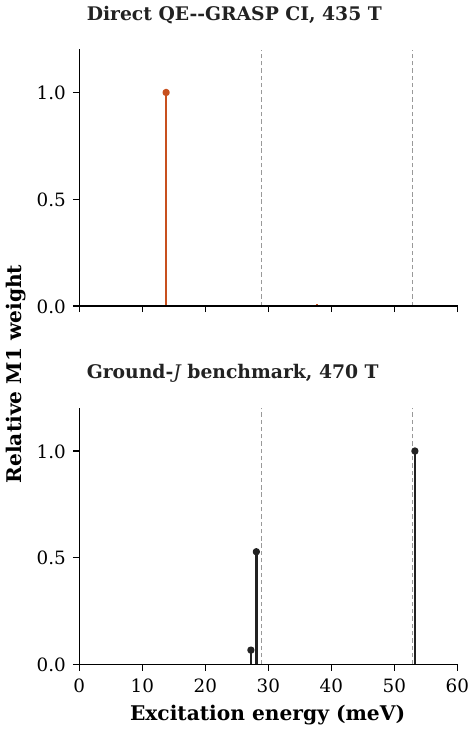}
\caption{NdCo$_5$ magnetic-dipole stick spectra. Upper panel: present direct spin-averaged QE--GRASP calculation (270-state atomic basis, $435$ T). Lower panel: independent ground-$J$ benchmark using the nominal crystal-field parameters and $470$ T exchange field from Ref.~\cite{passos2023}. Dashed lines are the experimental 5 K features at $28.9$ and $52.9$ meV. Intensities are normalized separately and are not an instrument-convolved neutron cross section. Only the $0$--$60$ meV window is displayed. The benchmark tests the single-ion operator conventions, not the first-principles potential.}
\label{fig:nd-ins}
\end{figure}

In NdCo$_5$ the hexagonal $A_{66}\langle r^6\rangle$ term strongly affects the low-temperature spectrum and easy-plane anisotropy. Figure~\ref{fig:nd-ins} compares the direct and neutron-parameter spectra. With the 270-state atomic basis, reconstructed $9\,a_0$ potential, and $435$ T basal-plane exchange field, the strongest low-energy magnetic-dipole transition is at $14.08$ meV for the Coulomb potential and $13.79$ meV for the spin-averaged KS potential. Experiment finds features near $28.9$ and $52.9$ meV at $5$ K \cite{passos2023}. At $435$ T, the bare ground-$J$ exchange step $2\mu_BB_{\ex}|g_J-1|$ is $13.73$ meV, and the crystal field shifts the first line by less than $0.4$ meV. Raising the field to $470$ T gives a bare step of $14.84$ meV and moves the strongest Coulomb transition to only about $14.9$ meV. At neither exchange field is the calculated crystal-field splitting large enough to reproduce the observed first line.

To test the operator conventions independently of the QE potential, we set $A_{20}\langle r^2\rangle=-240$ K, $A_{40}\langle r^4\rangle=A_{60}\langle r^6\rangle=0$, $A_{66}\langle r^6\rangle=1150$ K, and $B_{\ex}=470$ T, using the nominal PyCrystalField fit of Ref.~\cite{passos2023}. Without further adjustment, the ground-$J$ solver gives transitions at $27.25$ and $28.12$ meV and a stronger higher-energy line at $53.28$ meV. These agree with the measured scales near $28.9$ and $52.9$ meV and test the Stevens normalization and ground-$J$ diagonalization. They do not validate the full 270-state exchange operator or yield an instrument-resolved neutron cross section.

Table~\ref{tab:cfp} reports scalar-PBE coefficients, which differ from matrix elements integrated with the GRASP wavefunction. To compare with neutron-derived Stevens parameters, we express the \emph{directly integrated} ground-$J$ crystal-field matrix in the Stevens basis of Ref.~\cite{passos2023}:
\begin{equation}
P_J H_{\cf}^{kq}P_J=\theta_k\,{\cal A}_{kq}^{(J)} O_k^q,
\label{eq:effstevens}
\end{equation}
where $P_J$ projects onto the ground $J$, $\theta_k$ is its conventional Stevens factor, and ${\cal A}_{kq}^{(J)}$ is the resulting effective radial coefficient in kelvin. This fixes the Stevens normalization of the \emph{calculated crystal-field matrix}; it neither changes the solid-state potential nor fits experimental data. It is undefined when the corresponding rank is forbidden within the chosen $J$ manifold, as for rank 6 in Sm$^{3+}$ $J=5/2$.

\begin{table}[t]
\centering
\caption{NdCo$_5$ Stevens-equivalent crystal-field coefficients in K, calculated by projecting the directly integrated $9\,a_0$ GRASP ground-$J$ operator. Unlike Table~\ref{tab:cfp}, these entries contain the actual DF orbital matrix elements and use the same Stevens normalization as the neutron ground-$J$ model. Experimental values are from Ref.~\cite{passos2023}.}
\label{tab:stevens-eff}
\small
\begin{tabular}{lrrr}
\toprule
 & Coulomb+DF & Average KS+DF & Neutron-derived \\
\midrule
${\cal A}_{20}^{(J)}$ & $-278.2$ & $-209.2$ & $\sim-243$ \\
${\cal A}_{66}^{(J)}$ & $+104.4$ & $+81.8$ & $\sim+1150$ \\
\bottomrule
\end{tabular}
\end{table}

The calculated Coulomb rank-2 coefficient in Table~\ref{tab:stevens-eff} is comparable to experiment, but the hexagonal rank-6 coefficient is more than an order of magnitude too small. The scalar-PBE values of $284$--328 K at $4.5\,a_0$ (Table~\ref{tab:cfp}) therefore cannot be compared directly with the neutron-derived Stevens parameters. The DFT+DMFT calculation of Ref.~\cite{pourovskii2020} obtained about $1134$ K and identified RE--Co hybridization as the origin of the large sixth-order field. The corresponding erratum corrects printed Tb eigenvector coefficients without changing that interpretation \cite{pourovskiiErratum}. Improving the local all-electron potential may change the on-site field, but it cannot recover $4f$ hybridization omitted from the open-core Hamiltonian. The exchange field is an additional uncertainty: neutron fits give about $470$--535 T, depending on basis and implementation, whereas $435$ T is an inherited input rather than a relaxed field.

\section{Workflow for high-throughput and AI/ML screening}

We propose the atomic CFT calculation as an add-on to established structural and magnetic screening workflows \cite{htp2013,ml2026}. After selecting a structurally plausible RE compound and a collinear magnetic reference state, a band-structure code determines the valence charge, magnetization, and self-consistent local potential with the Hund-rule $4f$ shell treated as a magnetic core. The add-on receives the crystal structure, RE site symmetry, local Coulomb and XC potentials, and the magnetic reference direction. It does not infer crystal-field splittings from band eigenvalues. An optional inspection of bands and orbital populations can instead flag systems where the localized-$4f$ assumption or oxidation state is doubtful.

At each RE site, the potential is expanded in the allowed $V_{kq}(r)$ harmonics and converted to the Stevens convention. The atomic $4f^n$ Dirac--Fock radial spinors and angular tensors are reusable inputs, calculated once per ion and reference valence. Their contraction with $V_{kq}(r)$ gives the crystal-field matrix without further solid-state self-consistency. The zero-exchange Hamiltonian determines crystal-field levels. A separately specified $4f$--transition-metal exchange field gives exchange-split levels, magnetic-dipole intensities, and the RE angular free energy. The latter yields $K_{1,R}(T)$, $\Delta F_R(T)$, and equilibrium angles. A total anisotropy or thermal reorientation additionally requires a transition-metal contribution, which is not supplied by the atomic add-on. Atomic CI refines cases where excited-$J$ mixing affects the levels or anisotropy.

The QE calculation demonstrated here reconstructs local potentials from a collinear periodic calculation. For an all-electron ELK calculation the corresponding input is the RE muffin-tin potential resolved into spherical harmonics. Both must use compatible energy units, local axes, radial grids, and harmonic normalization before they can be contracted with the atomic tensors. Quantitative agreement between the two interfaces remains untested. The potential also needs independent checks inside the RE core region and for high-rank XC terms.

The resulting AI/ML descriptors include the ionic $4f^n$ occupation, $(L,S,J)$, atomic radial moments, site symmetry, $V_{kq}(r)$ and their matrix elements, the exchange-field input, crystal-field gaps, magnetic-dipole transitions, $K_{1,R}$, $\Delta F_R$, and the conditional $\theta(T)$ curve. They are physically defined targets for models that estimate local crystal fields or anisotropy from composition, geometry, and electronic density. The prediction must retain the potential convention, atomic basis, and transition-metal anisotropy separately. No AI/ML model is trained or benchmarked here.

Training labels must carry indicators of model sensitivity. Small excitation gaps, strong cancellation between inner and outer radial contributions, sensitivity to exchange fields, disagreement between Coulomb and spin-averaged potentials, high-rank XC-grid errors, and possible $4f$--band hybridization identify candidates for refinement. For the independent scalar-PBE test, replacing the FFT-grid XC coefficients by atom-centred values preserves the eight nonzero easy-direction signs but shifts individual plane--axis energies by $-21$ to $+6$ K/ion (Appendix~\ref{app:xcgrid}); the GRASP-contracted spin-dependent XC anisotropy remains unverified. A separate $LS$-term comparison suggests that excited-$J$ mixing changes the Pr plane--axis energy by about $10\%$ in that model. The fast calculation provides a screening estimate, not a validated quantitative anisotropy label. Structural stability, magnetic order, magnetization, and coercivity remain outside this add-on; an AI/ML search can use the screening results to select candidates for higher-level calculations and experimental tests.

\section{Discussion}

At fixed crystal potential, the spatial distribution of the $4f$ charge determines the weighting of the radial integral. The scalar-PBE reference orbitals have second radial moments 13--27\% larger than the GRASP Dirac--Fock spinors and place more weight at larger radii. Because this potential can change sign with radius, the difference in orbital localization changes the cancellation in Eq.~(\ref{eq:radial}) and hence $K_1$ at fixed crystal potential. In NdCo$_5$ and SmCo$_5$, this radial-shape effect exceeds the difference between the Dirac--Fock $4f_{5/2}$ and $4f_{7/2}$ spinors. The semilocal self-interaction error is consistent with the more diffuse PBE orbital, but the differing atomic reference configurations do not isolate that error.

Low-energy excitations also enhance the transverse response in Eq.~(\ref{eq:spectralK1}), producing a large local curvature without a comparable change in the plane--axis energy. The full angular free energy, rather than a large local $K_1$ alone, determines the equilibrium easy direction.

The $\theta(T)$ curves test the competition between the RE crystal field and the transferred Co anisotropy beyond the local curvature. In NdCo$_5$, thermal occupation of the atomic levels produces a cone, but the calculated interval starts below the measured one. The missing low-temperature cones in PrCo$_5$ and HoCo$_5$ show that the assumed fixed Co anisotropy and exchange fields do not capture the balance across the series. These results do not separate errors in the Co contribution, exchange field, and local crystal potential.

The $9\,a_0$ Nd and Sm radial integrals are numerically consistent; the crystal potential inside the RE pseudopotential region still requires an all-electron check. Appendix~\ref{app:tests} provides an independent nine-ion Coulomb comparison and a scalar-PBE XC integration checked for convergence of the integration grid at fixed electronic-structure inputs. It does not establish convergence with plane-wave cutoffs, $k$ mesh, or Co pseudopotential, nor determine the GRASP anisotropy with corrected high-rank XC.

Earlier full-potential calculations of $R\Co_5$ found that crystal-field parameters could depend on the orientation of the aspherical $4f$ charge \cite{hummler1996}. A subsequent comparison of first-order and self-consistent constrained-LSDA calculations, including polarization of closed shells by the $4f$ charge, showed that this response need not invalidate the fixed-crystal-field approximation \cite{buck1997}. We test its size in the Coulomb part of the magnetic-$4f$-core model across the $R\Co_5$ series. Valence relaxation changes the first-order anisotropy by $-11\%$ to $+3\%$ for the eight nonzero cases, and a linear-response calculation agrees with self-consistency within 0.014~meV. This supports first-order Coulomb anisotropy for initial screening in the tested model; it does not establish the complete noncollinear XC response.

For SmCo$_5$, the $373.7$ T independent reversal field exceeds the neutron-inferred $260$ T field by $113.7$ T. In the same 350-state Coulomb Hamiltonian, imposing these fields moves the dominant excited-multiplet line from $170.19$ to $185.46$ meV, against the observed feature near $167$ meV (Table~\ref{tab:smfield}). The fitted field is an effective spectroscopic parameter, whereas the reversal field comes from two collinear total energies. This comparison determines neither the small-angle exchange field nor an error in the atomic solver. A matched small-angle $4f$--Co response is required before this discrepancy can be resolved.

For NdCo$_5$, the frozen-$4f$ Hamiltonian omits RE--Co hybridization and the relaxed exchange field remains unknown. The contributions of this hybridization, the local-potential reconstruction, and high-rank XC treatment to the missing $A_{66}$ have not been separated. The successful experimental-parameter ground-$J$ benchmark points to these inputs, rather than to its operator conventions, as the source of the spectroscopic mismatch.

\section{Conclusions}

We have developed and tested a simple anisotropy add-on built on the established CFT calculations of RE magnets from the 1970s and 1980s. We retain the conventional integer-$4f^n$, approximately $LS$-coupled Hund-rule ionic states and integrate the nonspherical QE potential with GRASP Dirac--Fock spinors to calculate anisotropy and spectra for nine $R\Co_5$ compounds. In the calculated model the RE contribution favors the basal plane for Pr, Nd, Tb, Dy, and Ho and the $c$ axis for Sm, Er, and Tm. Small excitation gaps make the local curvature sensitive to the crystal potential and exchange field. Comparison with measured $K_1$ values exposes large errors in the negative curvature of several compounds, despite broad agreement in their easy directions. The total SmCo$_5$ anisotropy and the extracted Er contribution agree more closely with experiment.

The spatial dependence of the atomic wavefunction matters independently of the crystal-field coefficients. The scalar-PBE reference orbitals have second radial moments 13--27\% larger than the Dirac--Fock spinors. Their greater weight at larger radii changes the cancellation where $V_{kq}(r)$ varies in sign, and thus changes the anisotropy even at fixed potential. This effect exceeds the difference between the Dirac--Fock $4f_{5/2}$ and $4f_{7/2}$ radial functions in the Nd and Sm comparisons. The observed PBE--Dirac--Fock difference is not a controlled measure of self-interaction alone.

With a fixed transferred Co anisotropy, the thermal angular minimization produces plane--cone--axis sequences in PrCo$_5$, NdCo$_5$, and HoCo$_5$. The NdCo$_5$ Coulomb upper boundary is 265 K, compared with about 290 K experimentally, but the low-temperature cones in PrCo$_5$ and HoCo$_5$ are not reproduced.

In SmCo$_5$, the 350-state calculation with the experimentally inferred 260 T field yields Coulomb-potential dipole transitions at 31.24 and 170.19 meV, close to experiment, whereas imposing the independent 373.7 T collinear reversal field moves the lines away from experiment. In NdCo$_5$, the low-energy transition remains well below experiment, with a calculated sixth-rank field much smaller than the neutron-derived value. Independent tests limit first-order Coulomb relaxation changes to $-11\%$ to $+3\%$ for the tested frozen-charge model, but reveal XC-grid aliasing at ranks 4 and 6 and a strong dependence of $A_{20}$ on the Co Hubbard treatment.

CFATOM supplies CFT anisotropy and crystal-field splittings as inexpensive outputs for high-throughput DFT searches and AI/ML datasets. It does not determine structural stability or magnetic ordering, and no AI/ML predictor is trained here. Quantitative anisotropy requires a validated local potential, corrected high-rank and spin-dependent XC terms, relevant $4f$--Co hybridization, and an independently determined small-angle exchange field.

\begin{appendices}
\section{High-throughput and AI/ML screening procedure}\label{app:recipe}

The starting point is a structurally screened compound with a collinear magnetic reference state, assigned RE valence, and known site symmetry. A band-structure calculation with a magnetic Hund-rule $4f$ core supplies the self-consistent local potential, charge and spin densities, and the reference magnetization. At each RE site, the interface expands the nonspherical Coulomb and XC potentials in the real harmonics allowed by the site symmetry, using common units and local axes. For hexagonal $R\Co_5$ the relevant profiles are $V_{20}(r)$, $V_{40}(r)$, $V_{60}(r)$, and $V_{66}(r)$. This expansion can also use a validated all-electron muffin-tin potential, but the present numerical results come from QE.

The atomic input contains the $4f^n$ Hund-rule $(L,S,J)$ state, Dirac--Fock spinors, and angular matrices. Radial integration gives $H_{\rm CF}$ and, with the atomic Hamiltonian, zero-exchange crystal-field splittings. Specifying the effective exchange field gives exchange-split levels, transition strengths, and the full angular free energy. From this we obtain $K_{1,R}$, $\Delta F_R$, and the equilibrium angle, including its conditional temperature dependence when a transition-metal anisotropy is supplied. A collinear core reversal gives only a finite-reversal exchange diagnostic, not the relaxed small-angle field.

For AI/ML use, symmetry, potential harmonics, radial moments, exchange-field input, level gaps, and anisotropy can serve as descriptors or targets. Potential sensitivity, high-rank XC errors, radial cancellation, small gaps, uncertain RE valence, and possible $4f$ hybridization indicate which outputs require refinement. Candidates selected by this screening require higher-level calculations or experimental tests before their anisotropy can be considered quantitative.

\section{Numerical conventions and limitations}\label{app:numerics}

The same Stevens convention is used throughout: $f_{20}=3z^2-1$, $f_{40}=35z^4-30z^2+3$, $f_{60}=231z^6-315z^4+105z^2-5$, and $f_{66}=x^6-15x^4y^2+15x^2y^4-y^6$, where $(x,y,z)$ are unit direction cosines. We express the crystal potential in this convention before combining it with the atomic angular matrices. In the magnetic-core calculation the spherical $4f$ spin density contributes to the valence exchange--correlation field; we check that the local-potential harmonics obey RE site symmetry.

\begin{table}[H]
\centering
\caption{Input exchange fields for the ground-$J$ series and independent fields from collinear $4f$ reversal, $\Delta E_{\mathrm{flip}}=4\mu_B S B_{\ex}$. The single-ion Hamiltonian uses $H_{\ex}=+2\mu_B\bm B_{\ex}\cdot\bm S$, with the signed direction defined relative to Co. Finite-reversal fields are not relaxed small-angle exchange fields.}
\label{tab:fields}
\small
\begin{tabular}{lrrrrrrrrr}
\toprule
$R$ & Pr & Nd & Sm & Gd & Tb & Dy & Ho & Er & Tm \\
\midrule
$|B_{\ex}|$ (T)&486&435&391&342&312&289&261&242&225\\
Independent $4f$-flip field (T)&466&437&374&329&300&277&251&233&217\\
\bottomrule
\end{tabular}
\end{table}

The series integrations use $451$ points over $0\le r\le4.5\,a_0$, while the Nd and Sm CI calculations extend to $9\,a_0$ with different reconstruction conditions (Table~\ref{tab:qeprotocol}). The scalar-reference reintegration agrees with the original coefficients within $0.27$ K. Extending the integrations changes the spin-averaged ground-$J$ curvatures from $+117.2$ to $+115.2$ K/Sm and from $-172.6$ to $-165.1$ K/Nd. These differences cannot be assigned to the radial cutoff alone.

The atomic CI retains the Dirac--Coulomb interaction but omits Breit and QED corrections. The model assumes localized integer-valence $4f$ states. Quantitative predictions still require validation of the crystal potential inside the RE region, corrected high-rank and spin-dependent XC terms, and a small-angle $4f$--Co exchange field. Strongly mixed-valent or hybridized systems lie outside the present frozen-$4f$ description.

\section{Independent tests of the fixed-potential inputs}\label{app:tests}

We test the fixed-potential approximation, the XC field, sensitivity to the Co electronic structure, and exchange fields inferred from collinear reversal. The independent scalar-PBE calculation uses experimental lattice constants \cite{patrick2018}, a 17-electron Co pseudopotential, 45/480 Ry cutoffs, and a $6\times6\times7$ $k$ mesh. Its $4f$ radial reference differs from the GRASP Dirac--Fock spinors. The Coulomb $A_{20}\langle r^2\rangle$ differs from the original series by less than 3\% for Gd and Tb--Tm, but by 22.7\% in Nd and 8.2\% in Sm. The corresponding Nd and Sm $A_{66}\langle r^6\rangle$ values are $287.3$ and $200.7$ K, compared with $284.0$ and $184.0$ K in Table~\ref{tab:cfp}. These differences involve several changes in the underlying electronic structure and cannot be attributed to one parameter.

\subsection{\texorpdfstring{Self-consistent response to the aspherical $4f$ shell}{Self-consistent response to the aspherical 4f shell}}

The effect of an orientation-dependent $4f$ charge on the crystal-field potential was studied in full-potential calculations of $R\Co_5$ \cite{hummler1996}. Earlier comparisons of first-order and self-consistent anisotropies, including polarization of closed electron shells, found that the fixed-crystal-field approximation remained useful \cite{buck1997}. Here we test the same physical approximation within the magnetic-$4f$-core Coulomb calculation across the RE series. The spherical reference charge does not include the valence response to an aspherical $4f$ shell. We added the Hund-state charge of the $|J,J\rangle$ state, $\Delta\rho(\bm r)=u^2(r)/(4\pi r^2)\sum_{k=2,4,6}q_kP_k(\hat{\bm r}\cdot\bm e)$, with $q_k$ fixed by the Stevens factors, to the frozen core. Its Hartree potential enters the local potential, and the 4f--ion electrostatic energy is included. We then let the valence electrons respond self-consistently with $\bm e\parallel c$ and $\bm e\parallel a$. Table~\ref{tab:scf} compares the resulting energy difference with the first-order value from the spherical-core potential. Self-consistency changes the single-ion energy by $-11\%$ to $+3\%$; a linear-response evaluation from the same runs agrees with the self-consistent result to 0.014~meV.

\begin{table}[H]
\centering\small
\caption{Single-ion energy $E(\bm e\parallel a)-E(\bm e\parallel c)$ of the frozen Hund-state $4f$ charge (meV per $R$ ion), at first order in the spherical-core potential and with the valence solved self-consistently. Coulomb (Hartree) coupling; Gd is zero by symmetry. The ratios in the last column are calculated from the printed two-decimal energies.}
\label{tab:scf}
\begin{tabular}{lrrr}
\toprule
$R$ & First order & Self-consistent & Ratio \\
\midrule
Pr & $-13.00$ & $-11.56$ & 0.889 \\
Nd & $-7.30$ & $-7.10$ & 0.973 \\
Sm & $+14.31$ & $+14.79$ & 1.034 \\
Tb & $-24.95$ & $-23.78$ & 0.953 \\
Dy & $-29.28$ & $-28.31$ & 0.967 \\
Ho & $-14.01$ & $-13.92$ & 0.994 \\
Er & $+13.02$ & $+13.12$ & 1.008 \\
Tm & $+31.46$ & $+32.20$ & 1.024 \\
\bottomrule
\end{tabular}
\end{table}

When the aspherical charge also enters the exchange-correlation functional (NdCo$_5$, $4\times4\times4$ mesh), the XC contribution is linear in $\Delta\rho$ to 0.02~meV, the valence response adds about 0.01~meV, and removing the spherical $4f$ density from the XC background changes the XC term by 1.5\%. For this frozen-charge test, the first-order spherical-core potential reproduces the relaxed Coulomb single-ion anisotropy within 11\%. The full spin-dependent noncollinear XC response is not tested (Sec.~\ref{app:xcgrid}).

\subsection{Exchange-correlation coefficients without the real-space grid}\label{app:xcgrid}

The local XC potential varies rapidly near the RE core and is not accurately represented on the FFT grid. Its projection can therefore produce spurious high-rank crystal-field terms (aliasing). We evaluate the PBE XC contribution \cite{libxc2018} on a separate atom-centred radial and angular integration grid, using the plane-wave valence density and pseudopotential core density. Each coefficient measures the first-order change in $E_{\rm xc}$ per unit $4f$ charge multipole, evaluated for both valence-magnetization directions. Refining this integration grid changes the coefficients by less than 0.1\% at fixed electronic structure; it does not establish convergence of the underlying solid-state calculation. Table~\ref{tab:xcgrid} compares both projections for the same reference potential. The original nine-ion coefficients in Table~\ref{tab:cfp} used different electronic-structure conditions and need not agree with these values.

\begin{table}[H]
\centering\small
\setlength{\tabcolsep}{4pt}
\caption{Spin-averaged XC part of $A_{kq}\langle r^k\rangle$ (K), projected from the real-space (FFT) grid and evaluated on the atom-centred grid. Scalar-PBE $4f$ radial function cut at $4.5\,a_0$.}
\label{tab:xcgrid}
\begin{tabular}{lrrrrrrrr}
\toprule
 & \multicolumn{2}{c}{$A_{20}\langle r^2\rangle$} & \multicolumn{2}{c}{$A_{40}\langle r^4\rangle$} & \multicolumn{2}{c}{$A_{60}\langle r^6\rangle$} & \multicolumn{2}{c}{$A_{66}\langle r^6\rangle$} \\
$R$ & grid & atom & grid & atom & grid & atom & grid & atom \\
\midrule
Pr & $+226$ & $+220$ & $-3.4$ & $-7.6$ & $+2.2$ & $+5.2$ & $+86$ & $+132$ \\
Nd & $+185$ & $+178$ & $+0.2$ & $-5.6$ & $+0.5$ & $+3.9$ & $+43$ & $+100$ \\
Sm & $+144$ & $+136$ & $+2.1$ & $-4.6$ & $-2.9$ & $+2.7$ & $+12$ & $+67$ \\
Gd & $+118$ & $+108$ & $+9.4$ & $-2.7$ & $-7.1$ & $+1.8$ & $-14$ & $+46$ \\
Tb & $+189$ & $+184$ & $+8.7$ & $-1.0$ & $-4.4$ & $+3.3$ & $+43$ & $+82$ \\
Dy & $+170$ & $+165$ & $+7.9$ & $-1.6$ & $-2.7$ & $+2.8$ & $+12$ & $+68$ \\
Ho & $+152$ & $+147$ & $+12$ & $-0.5$ & $-7.7$ & $+2.2$ & $+11$ & $+54$ \\
Er & $+139$ & $+134$ & $+9.3$ & $-1.7$ & $-1.1$ & $+2.1$ & $-46$ & $+48$ \\
Tm & $+125$ & $+122$ & $-0.1$ & $-1.7$ & $+6.2$ & $+1.8$ & $-42$ & $+41$ \\
\bottomrule
\end{tabular}
\end{table}

The rank-2 \emph{XC components} differ by roughly 2--9\% between the two grids. This is not a universal 5\% bound on the total average-KS $A_{20}\langle r^2\rangle$, particularly where Coulomb and XC parts nearly cancel. At rank 4 and 6 the FFT-grid XC components are dominated by aliasing: $A_{40}$ and $A_{60}$ change sign for most ions, and the grid underestimates $A_{66}$ by 39--94~K, with the wrong sign for Gd, Er, and Tm. For the ground-$J$ model and fields of Table~\ref{tab:fields}, the atom-centred corrections shift the 4.2~K plane--axis energy by $-21$ to $+6$~K per ion without reversing its sign. The Coulomb coefficients are unaffected by the \emph{identified XC aliasing mechanism}: the electrostatic potential has a finite Fourier cutoff in the plane-wave calculation.

The same evaluation gives the spin-dependent part of the XC field, $s(V_{\uparrow}-V_{\downarrow})/2$ projected on the channel $s$ that carries the $4f$ asphericity. It changes $A_{20}\langle r^2\rangle$ by $-8$ to $+11$~K and the single-ion energy by at most 0.7~meV, but changes $A_{66}\langle r^6\rangle$ by $-61$ to $+40$~K, comparable to the spin-averaged XC part. Thus the spin-averaged part is more stable at rank 2 than at rank 6 for these inputs. The full spin-dependent operator must be included for quantitative sixth-rank anisotropy.

\subsection{Co Hubbard correction}

On a NdCo$_5$ cell with $a=5.02$~\AA, $c=3.9664$~\AA, 40/480~Ry, a 9-electron Co pseudopotential, a $4\times4\times4$ mesh, and the $4f$ radial weight taken from the core magnetization, $U=1.9$~eV and $J=0.8$~eV on the Co $3d$ states change the electrostatic $A_{20}\langle r^2\rangle$ from $-199$ to $-350$~K and the first-order single-ion energy from $-7.2$ to $-11.7$~meV, while $A_{66}\langle r^6\rangle$ changes only from 352 to 340~K. The 9-electron-Co test shows sensitivity to the Co Hubbard term, but cannot isolate the Nd discrepancy relative to the 17-electron series calculation. A quantitative comparison requires matched Co functionals, Hubbard projectors, pseudopotentials, and electronic-structure settings.

\subsection{\texorpdfstring{Exchange fields from $4f$ reversal}{Exchange fields from 4f reversal}}

The total-energy difference between collinear states with the $4f$ spin parallel and antiparallel to Co, $B_{\ex}=(E_{\uparrow}-E_{\downarrow})/(4\mu_BS)$, gives the second field row of Table~\ref{tab:fields}. For eight ions the results are about 0.96 of the working fields; for Nd the ratio is 1.01. In SmCo$_5$ the 67/720-Ry calculation changes the field by $-0.7\%$, whereas changing the $k$ mesh gives 190.6~T ($2\times2\times2$), 393.4~T ($3\times3\times3$), and 373.7~T ($6\times6\times7$). Earlier constrained reversals used different self-consistent inputs and cannot be compared as a matched $k$-mesh test. All these fields are finite-reversal diagnostics, not a relaxed small-angle exchange field.

Using $373.7$~T instead of the neutron-inferred $260$~T in the same $350$-state SmCo$_5$ Hamiltonian shifts both dominant Coulomb transitions above the measured features (Table~\ref{tab:smfield}). This varies the exchange field at fixed crystal potential.

\end{appendices}

\section*{Acknowledgments}
The work was supported by the U.S. Department of Energy Established Program to Stimulate Competitive Research (EPSCoR), Grant No. DE-SC0024284. Work at Ames National Laboratory was supported by the U.S. Department of Energy, Office of Science, Basic Energy Sciences, Materials Sciences and Engineering Division. Ames National Laboratory is operated for the U.S. Department of Energy by Iowa State University under Contract No. DE-AC02-07CH11358.

\end{document}


\maketitle
\section{Calculation boundary}
The nine-ion screening calculation uses 451-point $V_{kq}(r)$ profiles on $0\le r\le4.5a_0$, GRASP2018 $4f_{5/2}$ and $4f_{7/2}$ spinors, and ground-$J$ angular matrices. The Nd and Sm spectra use independent, full-precision $9a_0$ profiles and 270- and 350-state atomic-CI bases. Both calculations use fixed input exchange fields, not independently calculated relaxed small-angle $4f$--Co exchange fields. The spin-channel Kohn--Sham potential treated as a scalar is not the full spin-dependent relativistic operator.

\section{Reproduction of the 1986 two-parameter model}

The two-parameter model uses $H=B_{20}O_2^0+2\mu_BB_{\mathrm{ex}}(g_J-1)\bm J\cdot\bm n$, where $B_{20}=\alpha_J\langle r^2\rangle A_{20}$, $A_{20}=-750$~K~\AA$^{-2}$, and $B_{\mathrm{ex}}=150$~T for every ion. The Hartree--Fock radial moments, $J$, and $g_J$ follow Table~1 of Ref.~[11] in the main paper. Table~2 of that reference reports the zero-temperature plane--axis energy $K_R$ without Co anisotropy. We use that plane--axis energy, not the local curvature, in the comparison.

\begin{table}[ht]\centering\small
\caption{Independent reproduction of the published 1986 zero-temperature rare-earth (RE) anisotropy energies ($K_R$, K/ion). The maximum difference is 0.97 K, consistent with the rounded values reported in the original table. The QE--GRASP columns use the spin-averaged 4.5-$a_0$ potential at the same 150 T field and at the compound-dependent field, respectively; the crystal-field representation and radial reference also differ from the 1986 model.}
\begin{tabular}{lrrrr}\toprule
Ion & Published 1986 & Reproduced 1986 & Direct field, 150 T & Direct field, $B_R$ \\\midrule
Pr & $-116$ & $-115.64$ & $-71.80$ & $-129.86$ \\
Nd & $-74$ & $-73.97$ & $-81.35$ & $-81.62$ \\
Sm & $+108$ & $+108.79$ & $+139.86$ & $+147.28$ \\
Gd & $0$ & $0.00$ & $-0.42$ & $-0.42$ \\
Tb & $-160$ & $-159.73$ & $-287.31$ & $-285.27$ \\
Dy & $-154$ & $-153.60$ & $-279.60$ & $-289.25$ \\
Ho & $-58$ & $-58.39$ & $-128.50$ & $-142.39$ \\
Er & $+55$ & $+55.31$ & $+119.80$ & $+121.88$ \\
Tm & $+123$ & $+122.03$ & $+176.83$ & $+243.04$ \\\bottomrule
\end{tabular}
\end{table}

Agreement with the 1986 values checks the angular and exchange-field conventions. The direct calculation also changes the radial reference and includes higher-rank crystal-field terms, so its difference from the original model cannot be assigned to one approximation. The small Gd residual is not resolved as a physical anisotropy in the strict Hund-state limit.

\section{Exchange-field sign and time-reversal validation}

We use $H_{\mathrm{ex}}=+2\mu_B\bm B_{\mathrm{ex}}\cdot\bm S$ and $+h\bm J\cdot\bm n$ within a ground-$J$ multiplet. For even-rank electric crystal fields, time reversal leaves the eigenvalues, free energies, and anisotropy invariant under reversal of the exchange-field direction, while reversing the angular-momentum expectation values, including $\langle J_z\rangle$. A positive field magnitude alone does not fix the moment direction.

\section{\texorpdfstring{Stevens coefficients in the ground-$J$ multiplet}{Stevens coefficients in the ground-J multiplet}}
After radial integration, we express the crystal-field matrix within a fixed $J$ using the conventional Stevens operators, $P_JH_\mathrm{CF}^{kq}P_J=\theta_k{\cal A}_{kq}^{(J)}O_k^q$. The fitted matrix agrees with the Stevens form to within $4\times10^{-16}$; this checks the operator normalization, not the accuracy of the QE potential. For Sm$^{3+}$ ($J=5/2$), rank 6 is forbidden within the ground multiplet; the higher-rank terms remain active through excited-$J$ mixing and do not have a ground-$J$ Stevens-equivalent coefficient.
\begin{table}[ht]
\centering\small
\caption{Effective ground-$J$ Stevens coefficients from the $9a_0$ directly integrated Nd and Sm potentials, in K. ``--'' denotes an operator forbidden in the ground $J$.}
\begin{tabular}{llrrr}
\toprule
Ion & Potential & $\mathcal A_{20}^{(J)}$ & $\mathcal A_{40}^{(J)}$ & $\mathcal A_{66}^{(J)}$ \\
\midrule
Nd & electrostatic & -278.2 & -16.2 & +104.4 \\
Nd & average KS & -209.2 & -16.0 & +81.8 \\
Sm & electrostatic & -298.2 & -13.3 & -- \\
Sm & average KS & -235.1 & -9.6 & -- \\
\bottomrule
\end{tabular}
\end{table}
The experimentally fitted NdCo$_5$ parameters are approximately $\mathcal A_{20}=-243$ K and $\mathcal A_{66}=1150$ K in this convention. Both the directly integrated Coulomb and the average-KS potentials severely underestimate the hexagonal sixth-order term when evaluated with the atomic $4f$ wavefunction.

\section{\texorpdfstring{SmCo$_5$ full-CI exchange-field sensitivity}{SmCo5 full-CI exchange-field sensitivity}}
We diagonalize the same $350\times350$ GRASP atomic-CI Hamiltonian at different exchange fields, holding each crystal-field potential fixed. The transition list contains $M1$ dipole intensities from $\bm L+2\bm S$, and the quoted higher-energy transition is the strongest line associated with an excited $J$ multiplet rather than the second eigenvalue. No neutron powder cross section or resolution convolution is attempted.
\begin{table}[ht]
\centering\small
\caption{Full-CI SmCo$_5$ results, in kelvin per Sm for anisotropy. The lower and excited-multiplet line energies are in meV.}
\begin{tabular}{lrrrrr}
\toprule
Potential & $B_\mathrm{ex}$ (T) & $E_\mathrm{lower}$ & $E_\mathrm{inter}$ & $K_{1,R}$ & $F_R(a)-F_R(c)$ \\
\midrule
Coulomb & 260 & 31.24 & 170.19 & 145.9 & 221.4 \\
Coulomb & 300 & 33.32 & 175.58 & 156.5 & 227.0 \\
Coulomb & 391 & 37.61 & 187.77 & 176.7 & 237.0 \\
Average KS & 260 & 27.82 & 169.52 & 121.4 & 174.9 \\
Average KS & 300 & 29.85 & 174.92 & 128.7 & 178.8 \\
Average KS & 391 & 34.03 & 187.11 & 142.1 & 185.9 \\
\bottomrule
\end{tabular}
\end{table}
The 260 T field is inferred from neutron spectroscopy; 391 T is the working field of the earlier single-ion model. Neither is determined by the fixed-field atomic diagonalizations. The main text gives the conditional total anisotropy after adding the transferred Co contribution.

\section{Local anisotropy from the transverse response}
For the fast ground-$J$ Hamiltonian $H=H_{\rm CF}+h\mathbf J\cdot\mathbf n$, the zero-temperature energy curvature is:
\begin{equation}
K_1(0)=-\frac{h}{2}\langle J_z\rangle- h^2\sum_{n>0}\frac{|\langle0|J_x|n\rangle|^2}{E_n-E_0},\qquad h=2\mu_BB_{\rm ex}(g_J-1).
\label{eq:suppK1}
\end{equation}
The first term is the exchange-alignment energy; the second is negative and increases in magnitude as transverse excitation energies decrease. We evaluated both terms using the atomic angular matrices. Their sum agrees with the independently calculated curvature to better than $10^{-8}$ K for every case, and removing the crystal field restores zero anisotropy. In these nine spin-averaged ground-$J$ calculations, the first transition supplies more than 99.99\% of the transverse-response term. This observation applies to the ground-$J$ calculations here, not to an arbitrary multi-multiplet Hamiltonian.
\begin{table}[ht]
\centering\small
\caption{Spin-averaged potential at the ion-specific input exchange fields: first excitation at $c$ (meV), positive exchange term, negative transverse-response term, and local $K_1$ at zero and 4.2 K (all in K per ion).}
\begin{tabular}{lrrrrr}\toprule
Ion & $\Delta_c$ & $-h\langle J_z\rangle/2$ & $-h^2\chi_\perp$ & $K_1(0)$ & $K_1(4.2\,\mathrm K)$ \\\midrule
Pr & 2.71 & 261.0 & -1083.3 & -822.4 & -821.5 \\
Nd & 9.28 & 358.5 & -531.1 & -172.6 & -172.6 \\
Sm & 43.11 & 469.0 & -351.8 & 117.2 & 117.2 \\
Gd & 39.57 & 804.0 & -804.5 & -0.4 & -0.4 \\
Tb & 10.25 & 628.7 & -1108.2 & -479.5 & -479.5 \\
Dy & 4.68 & 485.3 & -1155.9 & -670.6 & -670.6 \\
Ho & 1.95 & 350.6 & -1355.1 & -1004.5 & -996.1 \\
Er & 8.69 & 243.8 & -157.2 & 86.7 & 86.7 \\
Tm & 16.70 & 151.1 & -39.3 & 111.9 & 111.9 \\
\bottomrule\end{tabular}
\end{table}
The Pr Coulomb model illustrates the effect of a small excitation gap: $\Delta_c=0.1156$ meV, $K_1(0)=-25170$ K/ion, and $K_1(4.2\,\mathrm K)=-4102$ K/ion. These values are local curvatures and must not be used as plane--axis anisotropy energies.

\section{Spatial cancellation of the local crystal-field matrix elements}
With the same real-harmonic conventions and GRASP spinors as in the main calculation, the radial kernel is $W_{kq}(r)=V_{kq}(r)\sum_{ab}\Gamma^k_{ab}[P_aP_b+Q_aQ_b]$. The signed fraction of a matrix element accumulated below a radius $r_c$ is $C_{kq}(r_c)=\int_0^{r_c}W_{kq}(r)dr/\int_0^{4.5a_0}W_{kq}(r)dr$. The cancellation factor is $\int_0^{4.5a_0}|W_{kq}|dr/|\int_0^{4.5a_0}W_{kq}dr|$. Neither measures the error of an all-electron reconstruction. The signed ratio $C_{kq}$ may exceed one when contributions from different radii have opposite signs.
\begin{table}[ht]
\centering\small
\caption{Rank-2 spin-averaged crystal-field integral. Signed fractions inside $0.8$ and $2.1\,a_0$, and absolute/signed cancellation factor. The values refer to the same $4.5\,a_0$ profiles used throughout the main series.}
\begin{tabular}{lrrr}\toprule
Ion & $C_{20}(0.8a_0)$ & $C_{20}(2.1a_0)$ & Cancellation factor \\\midrule
Pr & 0.00 & 1.81 & 6.43 \\
Nd & -0.02 & 1.37 & 4.51 \\
Sm & 0.12 & 1.26 & 3.62 \\
Gd & 0.03 & 1.66 & 3.80 \\
Tb & 0.22 & 1.17 & 2.44 \\
Dy & 0.24 & 1.17 & 2.42 \\
Ho & 0.37 & 1.14 & 2.13 \\
Er & 0.30 & 1.18 & 2.31 \\
Tm & 0.29 & 1.17 & 2.15 \\
\bottomrule\end{tabular}
\end{table}
The chosen $2.1\,a_0$ radius illustrates the rare-earth pseudopotential smoothing region. The large inner contribution explains why numerical convergence of the integrated pseudopotential does not establish the accuracy of the all-electron nonspherical field. A matched reconstructed potential is still necessary for quantitative anisotropy, especially when different radial regions cancel strongly.

\section{Thermal populations at fixed exchange fields}
We calculated how the fixed ionic levels are populated with increasing temperature, keeping the exchange field and crystal potential unchanged. For NdCo$_5$ the RE plane--axis free energy changes from $-81.6$ to $-26.7$~K/Nd between $4.2$ and $300$~K; for SmCo$_5$ the same spin-averaged ground-$J$ calculation changes from $+147.3$ to $+93.1$~K/Sm. This temperature dependence arises from the population of the fixed atomic levels alone. It is distinct from an equilibrium magnetic phase diagram, which requires the thermal variation of the Co moment and anisotropy.
\begin{figure}[ht]\centering
\includegraphics[width=.78\linewidth]{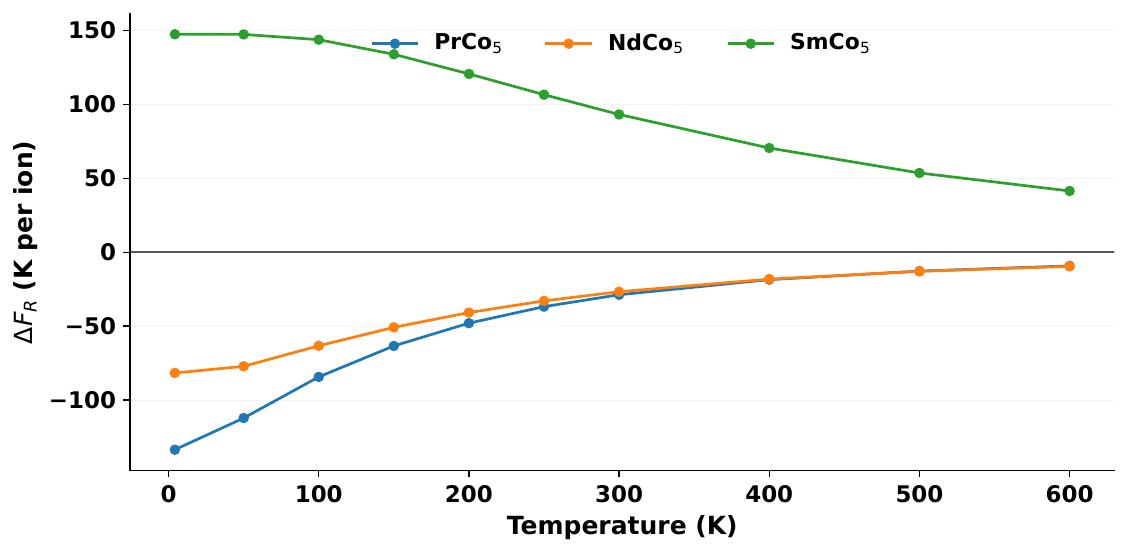}
\caption{Temperature dependence of the RE plane--axis free energy for PrCo$_5$, NdCo$_5$, and SmCo$_5$ in the spin-averaged KS ground-$J$ model. The compound-dependent exchange fields and crystal-field potentials are held fixed; only the thermal populations of the ionic levels change. Co anisotropy is excluded, so these curves do not give spin-reorientation temperatures.}
\end{figure}

\section{Conditional thermal angular minima}
The angular calculation extends the same ground-$J$ Hamiltonian across the $R\mathrm{Co}_5$ series. For compounds with known formula-unit volumes we add the fixed YCo$_5$ reference $K_{\rm Co}^{\rm ref}=7.4$~MJ/m$^3$ according to
\begin{equation}
 F_{\rm test}(\theta,\phi,T)=F_R(\theta,\phi,T)+K_{\rm Co}^{\rm ref}V_{\rm f.u.}\sin^2\theta.
\end{equation}
The energy conversion is $1$~K per formula unit $=(13.80649/V_{\rm f.u.}[\text{\AA}^3])$~MJ/m$^3$. The radial integration uses $4.5\,a_0$; the atomic wavefunctions and $B_{\mathrm{ex}}$ are held fixed. The polar angle was sampled in increments of $0.5^\circ$, the irreducible azimuthal sector in $5^\circ$ increments from $0$ to $30^\circ$, and the temperature in $5$~K increments. The reported boundaries locate changes in the minimum on this temperature grid. Neither $B_{\mathrm{ex}}$ nor the Co anisotropy varies with temperature in this model.

At $4.2$~K the calculated equilibrium angle is $90^\circ$ for Pr, Nd, Tb, Dy, and Ho and $0^\circ$ for Sm, Er, and Tm in both Coulomb and spin-averaged models, before or after adding the fixed Co reference. With $B_{\mathrm{ex}}$ varied by $\pm20\%$, these eight model ground-state orientations are unchanged at $4.2$~K. At $300$~K the angle can depend strongly on that same variation: for the Coulomb NdCo$_5$ model it changes from $0^\circ$ at $0.8B_{\mathrm{ex}}$ to approximately $28^\circ$ at $1.2B_{\mathrm{ex}}$. This sensitivity is one reason a transition temperature cannot be inferred from the fixed-input test.

\begin{table}[ht]
\centering\small
\caption{First excited-state gap (meV) at the reference $c$ axis and at the minimum of the single-ion free energy, from the spin-averaged crystal-field potential at $4.2$~K. The Co term changes the selected direction but does not enter the atomic spectrum at a fixed direction.}
\begin{tabular}{lrr}\toprule
Compound & $\Delta_c$ & $\Delta_{\rm easy}$ \\\midrule
PrCo$_5$ & 2.71 & 13.54 \\
NdCo$_5$ & 9.28 & 15.75 \\
TbCo$_5$ & 10.25 & 22.20 \\
DyCo$_5$ & 4.68 & 14.02 \\
HoCo$_5$ & 1.95 & 10.33 \\
SmCo$_5$ & 43.11 & 43.11 \\
ErCo$_5$ & 8.69 & 8.69 \\
TmCo$_5$ & 16.70 & 16.70 \\\bottomrule
\end{tabular}
\end{table}
The difference between $\Delta_c$ and $\Delta_{\rm easy}$ is largest when a low-lying excitation produces a strong response about a direction that is not the free-energy minimum. Neither gap alone determines the magnetization-reversal barrier.

\section{Calculated quantities for automated screening}
The descriptors use the $4.5\,a_0$ spin-averaged ground-$J$ model with fixed ion-specific exchange fields. We compare $0.8B_{\mathrm{ex}}$ and $1.2B_{\mathrm{ex}}$ with the nominal field to assess the response to an imposed exchange-field change. They measure sensitivity to the exchange-field input, not statistical uncertainty. The main text gives the RE plane--axis energies and curvatures; the $c$-axis gaps and transverse contributions are tabulated above. The ratio $C_{20}(2.1a_0)$ measures the \emph{signed} contribution from the inner radial region to the crystal-field matrix element, not the amount of $4f$ charge there. The difference $\delta_{\mathrm{pot}}=|\Delta F_R^{\mathrm{Coul}}-\Delta F_R^{\mathrm{avg\,KS}}|$ measures sensitivity to the choice of crystal potential, not statistical uncertainty.
\begin{table}[ht]\centering\small
\caption{Additional ground-$J$ screening diagnostics for the nine ions: the signed radial share, the Coulomb--KS spread (K/ion), and the change in plane--axis energy (K/ion) under an imposed $\pm20\%$ exchange-field variation. The latter two quantities are model sensitivities, not statistical errors. All values use $4.5\,a_0$ profiles; higher-rank spin-averaged XC has not been validated.}
\setlength{\tabcolsep}{6pt}
\begin{tabular}{lrrr}\toprule
Ion & $C_{20}(2.1a_0)$ & $\delta_{\mathrm{pot}}$ & $\delta_{\pm20\% B}\Delta F_R$ \\\midrule
Pr & 1.81 & 69.2 & -1.1 \\
Nd & 1.37 & 20.8 & -0.0 \\
Sm & 1.26 & 36.3 & +1.5 \\
Gd & 1.66 & 0.3 & +0.0 \\
Tb & 1.17 & 51.2 & +0.9 \\
Dy & 1.17 & 68.9 & +0.6 \\
Ho & 1.14 & 6.3 & -0.6 \\
Er & 1.18 & 18.3 & +1.2 \\
Tm & 1.17 & 4.5 & +67.0 \\
\bottomrule\end{tabular}\end{table}
Screening thresholds should depend on the compound and operating temperature; neither a gap nor $K_1$ provides a universal cutoff. In particular the NdCo$_5$ neutron mismatch is a known model failure despite its relatively modest Coulomb--KS spread, while the very large Pr and Ho local curvatures reflect their low-energy transverse response.

\section{Gd: strict Hund limit}
For a pure $4f^7\,{}^8S_{7/2}$ ground term, $L=0$ and its first-order rank-2, 4, and 6 electric crystal-field matrix elements vanish. Replacing the GRASP tensor by the strict Hund limit gives $K_1=0$ to $2.3\times10^{-13}$ K in our numerical test. The nonzero result of about $-0.42$ K/Gd with the retained GRASP atomic tensor therefore comes from terms beyond the pure $L=0$ approximation. We do not treat this small residual as a quantitatively predicted Gd anisotropy, because the all-electron nonspherical potential has not been validated.

\section{\texorpdfstring{SmCo$_5$: exploratory collinear $4f$-core reversal}{SmCo5: exploratory collinear 4f-core reversal}}
The following SmCo$_5$ test compares fully reversed collinear $4f$ spin densities, not infinitesimal rotations. It uses the same lattice, ultrasoft PBE pseudopotentials, and frozen $4f^5$ charge, with a spherical core spin density of magnitude $5\,\mu_B$. Co states, atomic positions, $40/480$-Ry cutoffs, and 0.01-Ry smearing are held fixed. The self-consistency residuals are below order $10^{-7}$~Ry.

The effective collinear reversal scale is defined by
\begin{equation}
\Delta E=E_{4f\uparrow}-E_{4f\downarrow},\qquad B_{\rm col}=\frac{\Delta E}{4\mu_B S},\qquad S=\frac52,
\end{equation}
where the valence spin quantization axis is chosen along the Co magnetization. Positive $\Delta E$ favors the $4f$ spin antiparallel to Co. In this notation $B_{\rm col}$ is the parameter of a rigid bilinear mapping of two fully reversed states; it is not calculated from the transverse small-angle susceptibility.

\begin{table}[ht]
\centering\small
\caption{Matched, converged SmCo$_5$ collinear magnetic-core tests. The global valence magnetization $M_v$ is constrained to $8\,\mu_B$ in the first and third rows; the second row allows it to relax. The values are preliminary because they are not extrapolated in k mesh, basis cutoff, or noncollinear rotation.}
\label{tab:reversal}
\begin{tabular}{llrrrr}
\toprule
k mesh & valence constraint & $M_v^\downarrow$ & $M_v^\uparrow$ & $\Delta E$ & $B_{\rm col}$ \\
& & ($\mu_B$) & ($\mu_B$) & (meV) & (T) \\
\midrule
2$\times$2$\times$2 & fixed $8\,\mu_B$ & 8.00 & 8.00 & 130.17 & 224.9 \\
2$\times$2$\times$2 & relaxed & 7.54 & 8.62 & 97.88 & 169.1 \\
3$\times$3$\times$3 & fixed $8\,\mu_B$ & 8.00 & 8.00 & 146.79 & 253.6 \\
\bottomrule
\end{tabular}
\end{table}

Releasing the valence constraint changes the total moment and lowers the reversal energy, but the calculation does not separate the Co and Sm valence contributions. The difference between the two meshes shows numerical sensitivity and cannot establish agreement with the neutron-inferred field.

To show the spectroscopic sensitivity to this preliminary field, Table~\ref{tab:reversalspec} reports the strongest low-energy and excited-multiplet magnetic-dipole transitions from the \emph{same} GRASP--QE full-CI crystal-field Hamiltonian, with only $B_{\mathrm{ex}}$ changed. These are fixed-field single-ion evaluations, not jointly self-consistent spectra of the reversed states.
\begin{table}[H]
\centering\small
\caption{SmCo$_5$ M1 transitions (meV) at fixed fields. The neutron features lie near $31$ and $167$~meV. The Coulomb and spin-averaged crystal fields are the already calculated full-precision $9\,a_0$ radial profiles; no spectral parameter is fitted in this table.}
\label{tab:reversalspec}
\begin{tabular}{llrr}
\toprule
Potential & $B_{\mathrm{ex}}$ (T) & low-energy M1 & excited-multiplet M1 \\
\midrule
Coulomb & 169.1 & 25.97 & 157.86 \\
Coulomb & 224.9 & 29.30 & 165.44 \\
Coulomb & 260.0 & 31.24 & 170.19 \\
Spin-averaged KS & 169.1 & 22.67 & 157.19 \\
Spin-averaged KS & 224.9 & 25.93 & 164.77 \\
Spin-averaged KS & 260.0 & 27.82 & 169.52 \\
\bottomrule
\end{tabular}
\end{table}
A full reversal and a small rotation give different exchange fields when higher-order angular terms matter:
\begin{equation}
E(\theta)-E(0)=A(1-\cos\theta)+C(1-\cos\theta)^2+\cdots.
\end{equation}
The local curvature gives $B_{\rm curv}=A/(2\mu_BS)$, whereas reversal gives $B_{\rm col}=(A+2C)/(2\mu_BS)$ already at this order. The two are equal only when the higher-order response is negligible. In the present test, releasing the valence constraint lowers the reversal energy by $32.30$~meV (about $25\%$), and changing the fixed-magnetization mesh from $2\times2\times2$ to $3\times3\times3$ changes it by $16.62$~meV (about $13\%$). Consequently, no field accuracy can be assigned from these two meshes. The collinear calculation does not determine $E(\theta)$ at intermediate core angles. The relaxed small-angle response and all-electron potential remain untested.